\documentclass[conf]{new-aiaa}
\usepackage[utf8]{inputenc}
\usepackage{booktabs}
\usepackage{float}
\usepackage{graphicx}
\usepackage{amsmath}
\usepackage[version=4]{mhchem}
\usepackage{siunitx}
\usepackage{longtable,tabularx}
\usepackage{tikz}
\usetikzlibrary{arrows.meta, positioning, shapes.geometric}
\usetikzlibrary{arrows.meta,positioning,calc,fit}
\usepackage{subcaption}
\usepackage{soul}
\title{MuDS-SCA: Multiclass Decision Support for Satellite Conjunction Avoidance Using Explainability-Focused Machine Learning}

\author{Yeo Keyuan, Sean\footnote{Research Engineer,  Satellite Technology and Research Centre, Department of Electrical and Computer Engineering}, Shu Ting Goh\footnote{Lecturer, Satellite Technology and Research Centre, Department of Electrical and Computer Engineering, Senior Member} and Sheral Crescent Tissera \footnote{Assistant Professor,  Satellite Technology and Research Centre, Department of Electrical and Computer Engineering\\\\Copyright © 2027 by the American Institute of Aeronautics and Astronautics, Inc. All rights reserved.}}
\affil{Satellite Technology and Research Centre\\ National University of Singapore, Singapore}

\begin{document}

\maketitle
%
%
\begin{abstract}
Over the last five years, the number of satellites in Low Earth Orbit (LEO) has grown exponentially, resulting in a sharp increase in conjunction events with probability of collision (Pc) above the Risk Mitigation Maneuver (RMM) threshold. With the continued deployment of mega-constellations, satellite operators are expected to receive significantly more Conjunction Data Messages (CDMs). This has driven interest in machine learning models for predictive conjunction risk assessment to support advanced mitigation planning and provide time for conjunction screening. Existing ML approaches typically provide only Pc predictions for decision making, without incorporating geometric features and tracking quality, potentially leading to unnecessary maneuvers. This paper presents a multiclass decision support framework for satellite  conjunction avoidance (MuDS-SCA) that formulates conjunction risk assessment, jointly modeling 1) risk profile using Pc together with geometric features and 2) tracking quality profile. 
In addition, to address the rarity of critical conjunction events, the framework incorporates targeted dataset augmentation, power-based class weighting, and priority-event replication to improve the identification of high-priority conjunctions.
The proposed dual-head architecture improved classification performance across the evaluated models, with Light Gradient Boosting Machine (LightGBM) and Explainable Boosting Machine (EBM) achieving competitive external-test results. EBM achieved the highest Operational Classification Score (OCS3) of 0.691, representing a 14.2\% improvement over the last-reported-risk prediction (LRP) baseline. Its C1 Recall also increased from 0.429 to 0.738, corresponding to a 72.0\% relative improvement. Beyond classification performance, EBM offers intrinsic interpretability by linking individual predictions to physically meaningful conjunction features, enabling satellite operators to prioritize events according to their operational risk criteria. These findings highlight the significance and timeliness of explainable ML in advancing transparent, risk-informed conjunction sieving and prioritization, aligning with recent guidance from the NASA CARA Compendium.
\end{abstract}



\section{Nomenclature}

{\renewcommand\arraystretch{1.0}
\noindent\begin{longtable*}{@{}l @{\quad=\quad} l@{}}

$P_c$ & Probability of collision \\
$d_{\mathrm{miss}}$ & Predicted miss distance, m \\
$r_R$ & Radial component of relative position, m \\
$\sigma$ & Standard deviation \\
$N$ & Number of samples \\
$K$ & Number of classes \\
$n_c$ & Number of samples in class $c$ \\
$w_c$ & Weight assigned to class $c$ \\
$\alpha$ & Power-weighting exponent \\
$p_{\mathrm{risk}}$ & Risk-profile class-probability estimate \\
$p_{\mathrm{tracking}}$ & Tracking-quality class-probability estimate \\
$\tau_{\mathrm{risk}}$ & Risk-profile decision threshold \\
$\tau_{\mathrm{tracking}}$ & Tracking-quality decision threshold \\
$p_t$ & Net-benefit decision threshold probability \\
$\beta_{0,h}$ & EBM intercept for prediction head $h$ \\
$f_{j,h}$ & Feature contribution for prediction head $h$ \\
$s_h$ & Additive score for prediction head $h$ \\
$\mathbf{C}$ & Asymmetric misclassification cost matrix \\

\end{longtable*}}

\section{Introduction}
\label{sec:introduction}

\lettrine{T}{he} best predictor of future events is
probably past events. In 2019, there were approximately
800 active satellites in LEO, a number that has grown
to more than 15,000 as of April 2026~\cite{LEOLABS}.
Future projections indicate that the LEO satellite
population could surpass 50,000 by the early 2030s,
driven by the planned expansion of megaconstellations
such as TeraWave, Starlink, Amazon Leo, Guowang,
and OneWeb~\cite{JayAllen}.

The rapid growth of the satellite population has
increased the volume of conjunction data messages
(CDMs) received and the frequency of collision
avoidance maneuvers. In 2019, the Korea Aerospace
Research Institute (KARI) received approximately
20,000 CDMs annually. By 2023, this number had
increased tenfold to approximately 200,000
CDMs~\cite{KARI}. Similarly, based on the semiannual
updates published by SpaceX, the average annual
risk mitigation maneuver rate per Starlink satellite
increased from 3.92 in 2022 to 11.87 in 2024.
This corresponds to approximately one additional
maneuver per satellite per quarter~\cite{HughLewis2}.

These trends indicate increasing pressure on
conjunction assessment and collision avoidance
operations, particularly as fragmentation events
could further contribute to the growth of the
orbital debris population. Historically, NASA's
risk mitigation maneuver (RMM) threshold of
$P_c=10^{-4}$ has been widely referenced~\cite{krage2023nasa}, with
its selection associated with the relationship
between residual collision risk and maneuver
frequency discussed by Foster~\cite{Foster}.
With the growth of megaconstellations, alternative
approaches to risk mitigation planning have been
investigated~\cite{HughLewis}, anticipating changes
in operational practices to manage residual risk.
In 2024, SpaceX reduced its RMM threshold to
$P_c=10^{-6}$~\cite{spacex_gen1_2024}, followed
by a further reduction to $3\times10^{-7}$ in
2025~\cite{spacex_gen1_gen2_2025}. With a growing
satellite population and increasingly conservative
risk mitigation thresholds, CDM alert volumes
are expected to rise substantially. The resulting
operational burden makes purely manual conjunction
assessment increasingly difficult to scale,
motivating AI/ML approaches for early risk
prediction, conjunction screening, and
alert prioritization.

Efforts to apply ML models to conjunction risk
assessment have been ongoing since 2019, when
the ESA Spacecraft Collision Avoidance Challenge
catalyzed research in this area by making
conjunction data publicly available~\cite{ESA_challenge}.
Because actual collision outcomes are extremely
rare and definitive operational ground truth is
difficult to establish, many studies rely on
retrospective reference labels, commonly using
the final CDM in an event sequence as the
prediction target and earlier CDMs as inputs.
Within this setting, ML models for predicting
$P_c$ have been investigated by commercial
companies and government agencies
~\cite{Abay,ESA}. These approaches aim to
identify potentially critical conjunctions
earlier, allowing analysts to prioritize events
that may become operationally significant.
Such predictions are commonly framed as
Go/No-go decisions, consistent with the NASA
CARA Compendium~\cite{NASACARA}, which
highlights the potential of AI/ML for
conjunction triage and prioritization.

In parallel, the increasing availability of
on-demand satellite and debris tracking presents
opportunities to identify conjunctions requiring
additional tracking, particularly when the
quality of secondary covariance information
is poor. This motivates a complementary
Good-track/Bad-track prediction task.
Metz investigated ML approaches for predicting
positional uncertainty at the time of closest
approach (TCA), including decision trees and
long short-term memory (LSTM) networks
~\cite{Metz}. Subsequent work by commercial
space situational awareness (SSA) providers,
including Slingshot Aerospace~\cite{Slingshot}
and Neuraspace~\cite{Neuraspace}, explored
multi-feature ML models and diffusion-based
approaches for covariance prediction.
More recently, Choumos~\cite{Chuomos}
discussed emerging trends in AI-based
space safety, including developments in
data-driven orbit prediction and collision
avoidance.

Despite this progress, three gaps remain in
the existing literature on ML-based conjunction
assessment:

\begin{enumerate}
    \item \textbf{Over-reliance on collision probability.}
    Much of the current literature remains
    centered on $P_c$ as the principal
    prediction target. While $P_c$ is a
    critical operational metric, it alone
    does not fully describe the physical
    geometry of a conjunction. Factors
    such as miss distance and radial
    separation are also relevant to
    conjunction severity and maneuver
    decisions.

    \item \textbf{Limited integration of tracking quality.}
    Risk-profile prediction and tracking-quality
    assessment are commonly investigated as
    separate tasks. However, an elevated
    collision risk may require different
    operational responses depending on
    the reliability of the supporting
    tracking information. Jointly considering
    both aspects could improve conjunction
    screening and prioritization.

    \item \textbf{Limited interpretability of ML decisions.}
    Although ML models offer the scalability
    needed to manage increasing conjunction
    volumes, predictive performance alone
    does not explain the factors influencing
    individual assessments. In high-stakes
    applications, where incorrect decisions
    may have significant consequences,
    reliance on post-hoc explanations of
    black-box models raises concerns about
    the faithfulness of these explanations
    to the underlying model behavior~\cite{rudin2019stop}.
    Given the safety implications of conjunction
    avoidance decisions, intrinsically interpretable
    models provide a means to examine how
    individual predictions relate to physically
    meaningful conjunction parameters.

\end{enumerate}

Addressing these gaps is particularly important
as increasing conjunction volumes place greater
demands on operational screening and prioritization.
This motivates the development of a multiclass
decision-support framework for satellite conjunction
avoidance (MuDS-SCA) that combines collision risk,
encounter geometry, and tracking quality within
a common decision-support structure, while retaining
the ability to explain individual predictions.

The remainder of this paper is organized as follows.
Section~\ref{sec:research_contributions} presents the research contributions,
while Section~\ref{sec:dataset} describes dataset preparation,
temporal sampling, feature construction, and
data augmentation. Section~\ref{sec:methodology} presents the
machine-learning methodology, including classification
architectures, class-imbalance management,
decision-policy optimization, and model interpretability.
Section~\ref{sec:results} evaluates model performance and
benchmarking against the LRP baseline, while
Section~\ref{sec:ebm_explainability_results} examines the explainable conjunction
decision-support capabilities of EBM
(Explainable Boosting Machine) through global
interpretability and individual conjunction
case studies. Section~\ref{sec:conclusion} concludes the paper
and discusses potential future work.

\section{Research Contributions}
\label{sec:research_contributions}

To address the gaps highlighted in Section~\ref{sec:introduction}, this paper proposes the MuDS-SCA framework. Rather than relying
solely on $P_c$ prediction, the framework combines
collision risk, encounter geometry, and tracking quality
to support the screening and prioritization of
conjunction events.

To evaluate the proposed framework, five machine-learning
classifiers are investigated using physics-informed features
and different class-imbalance management strategies.
The retained classifiers are subsequently evaluated through
two complementary benchmarking tasks. First, binary
priority-event detection is compared against a
collision-probability-only last-reported-risk prediction
(LRP) baseline. Second, four-state operational decision
classification is evaluated against a full LRP baseline
that incorporates conjunction risk, encounter geometry,
and tracking quality. Model-specific decision thresholds
are developed using the development population and
evaluated on an independent external-test dataset.
Based on the resulting classification performance and
the importance of interpretability for operational
decision-making, EBM is selected for further
explainability analysis.

The main contributions of this paper are summarized as follows:

\begin{enumerate}

    \item \textbf{Multiclass operational decision support.}
    Combines predictions from the risk-profile
    (Go/No-go) and tracking-quality
    (Good-track/Bad-track) heads into four
    operational decision states (C1--C4),
    enabling the prioritization of
    conjunction events for maneuver consideration and
    additional tracking. The four operational decision states and their corresponding
    responses are summarized in Table~\ref{tab:operational_categories}. Through this framework, we provide a basis for
    distinguishing between conjunctions requiring
    maneuver consideration and those requiring
    additional tracking.

    \item \textbf{Multi-stage treatment of the rare-event challenge.}
    Addresses the scarcity of critical conjunctions through
    three complementary strategies: \emph{rare-event retention}
    using TTLU-based temporal sampling, \emph{rare-event
    representation} through covariance-based data augmentation,
    and \emph{rare-event learning} using power-based class
    weighting and priority-event replication. Together, these strategies
    address different aspects of class imbalance to
    improve the identification of rare but operationally
    important conjunction events.

    \item \textbf{Explainable operational decision support.}
    Uses EBM's intrinsic interpretability to trace risk-profile
    and tracking-quality predictions to physically meaningful
    CDM features, supporting transparent decision review and
    investigation of critical classification failures. Through this capability, we provide a means to examine the factors influencing individual conjunction assessments beyond their final classifications.

    \item \textbf{Performance benchmarking against conventional
    conjunction screening.}
    Evaluates the proposed framework against a
    collision-probability-only LRP baseline for binary
    priority-event detection and a full LRP baseline
    for four-state operational classification.
    Through these benchmarks, we establish a common basis for assessing the predictive value of the proposed framework relative to conventional conjunction screening approaches.

\end{enumerate}

In summary, the study is motivated by operational constraints, including the increasing scale of conjunction risk assessment, time required for
conjunction screening, risk management thresholds, and tracking limitations. As such, the proposed approach aims not only to improve classification performance but also to better align ML-based
conjunction assessment with the needs of space traffic operations.

\begin{figure*}[!t]
    \centering
    \includegraphics[
        width=\textwidth,
        keepaspectratio
    ]{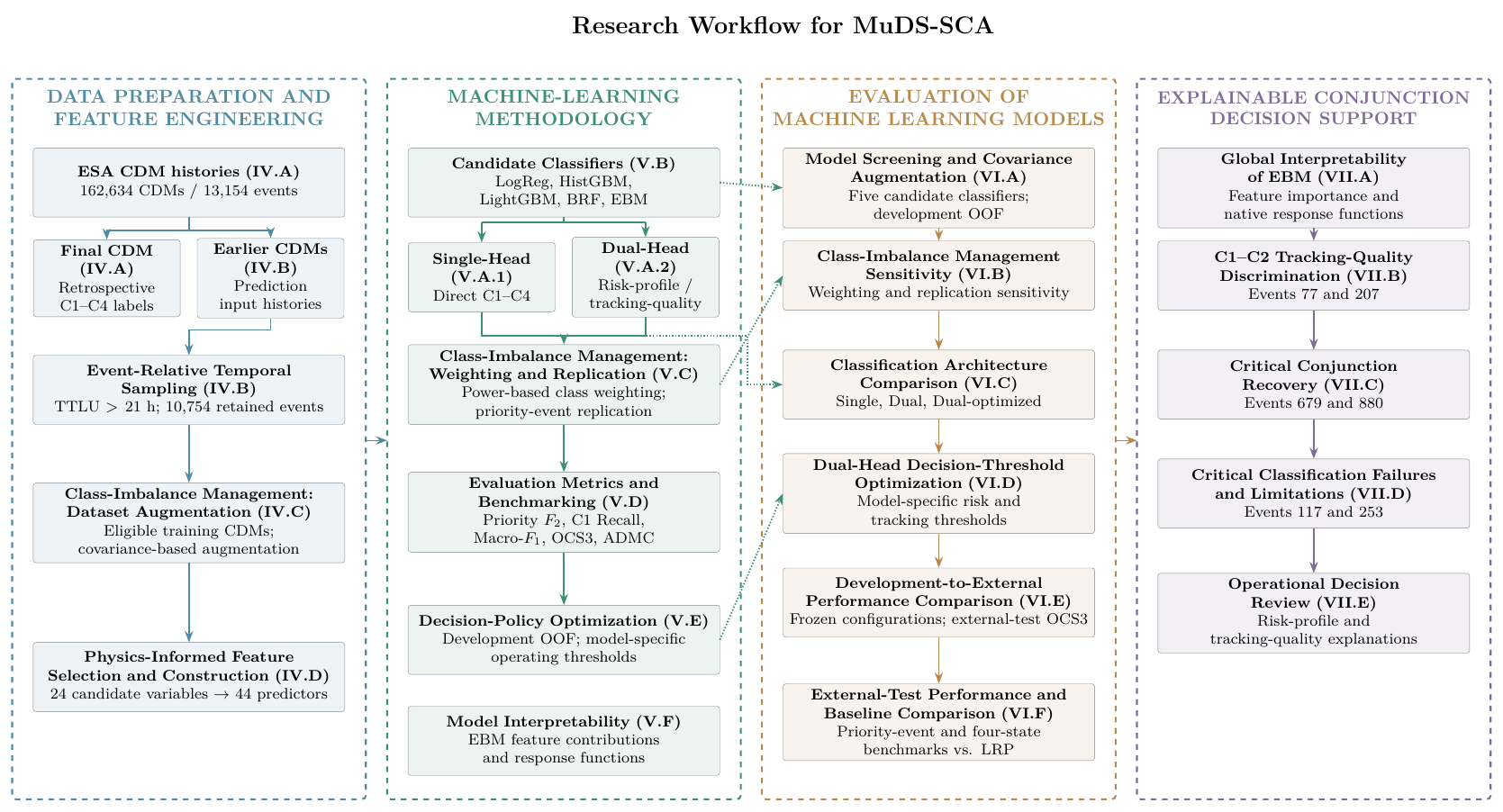}

    \caption{Research workflow for MuDS-SCA,
    encompassing data preparation and feature
    engineering, machine-learning methodology,
    evaluation of machine-learning models, and
    explainable conjunction decision support.
    Subsection references indicate the corresponding
    stages of the study.}

    \label{fig:research_workflow}
\end{figure*}

Figure~\ref{fig:research_workflow} summarizes the research workflow for MuDS-SCA, from data preparation
and feature engineering to machine-learning methodology, model evaluation, and explainable conjunction decision support. The workflow incorporates class-imbalance
management, single-head and dual-head classification architectures, and external-test benchmarking to evaluate the proposed framework.

\begin{table*}[!t]
    \centering
    \caption{Operational categories, decision labels, and corresponding responses in the proposed framework.}
    \label{tab:operational_categories}

    \small
    \renewcommand{\arraystretch}{1.15}
    \setlength{\tabcolsep}{5pt}

    \begin{tabular}{c l l p{7.5cm}}
        \hline
        \textbf{Label} &
        \textbf{Category} &
        \textbf{Operational decision} &
        \textbf{Description / rationale} \\
        \hline

        C1 & Go, good-track & Maneuver consideration &
        The conjunction event is actionable and supported by reliable tracking data.
        Since both the collision risk and track quality justify intervention,
        the event is prioritized for avoidance maneuver consideration. \\

        C2 & Go, bad-track & High-priority tracking &
        The event may require operational action, but the available tracking
        information is not sufficiently reliable. Therefore, the object is
        assigned high-priority tracking to improve tracking quality before
        confirming a Maneuver decision. \\

        C3 & No-go, bad-track & Low-priority tracking &
        The event does not currently justify an avoidance maneuver,
        although the track quality remains poor. As a result, the object
        continues to be monitored under low-priority tracking for
        further assessment. \\

        C4 & No-go, good-track & Ignore &
        The event presents neither a significant collision threat nor a
        tracking deficiency. Because no maneuver or additional tracking
        effort is required, no additional action is indicated under the adopted criteria. \\

        \hline
    \end{tabular}
\end{table*}


\section{Data Preparation and Feature Engineering}
\label{sec:dataset}

This study uses the dataset from the European Space
Agency's 2019 Spacecraft Collision Avoidance Challenge,
comprising conjunction data messages (CDMs) collected
between 2015 and 2019~\cite{ESA_challenge}.
The dataset contains 103 features, including collision
probability ($P_c$), time to closest approach (TCA),
miss distance, radial separation, and along-track
covariance information.

Data preparation involves decision labeling and exploratory analysis, event-relative temporal sampling, covariance-based data augmentation, and physics-informed feature construction to improve the
representation of rare priority conjunction events.

\subsection{Decision Labeling and Exploratory Analysis}
\label{sec:dataset_labeling}

The reference decision state of each conjunction event was
determined using its final CDM. An event was classified as
having a high-risk profile (\emph{Go}) when all three
conditions were satisfied:

\begin{equation}
    P_c > 3\times10^{-7}, \qquad
    d_{\mathrm{miss}} < 2~\mathrm{km}, \qquad
    |r_R| < 300~\mathrm{m},
\end{equation}

where $P_c$ denotes collision probability, $d_{\mathrm{miss}}$
is the predicted miss distance, and $r_R$ represents the
radial component of relative position. These thresholds
were informed by operational criteria from
Starlink~\cite{spacex_gen1_gen2_2025},
OneWeb~\cite{oneweb}, and the radial-separation
guideline adopted by KARI~\cite{KARI}.
Events satisfying all three conditions were labeled
1 (\emph{Go}), while the remaining events were
labeled 0 (\emph{No-go}).

For tracking quality, secondary along-track positional
uncertainty was selected as the principal indicator.
Following Alfano~\cite{Alfano}, which relates the
required secondary positional accuracy to approximately
half the conjunction miss distance, a threshold of
1~km was adopted for the secondary along-track
$1\sigma$ uncertainty. Events exceeding this threshold
were labeled 1 (\emph{Bad-track}), while the remaining
events were labeled 0 (\emph{Good-track}).

\begin{figure*}[htbp]
    \centering
    \includegraphics[width=\textwidth]
    {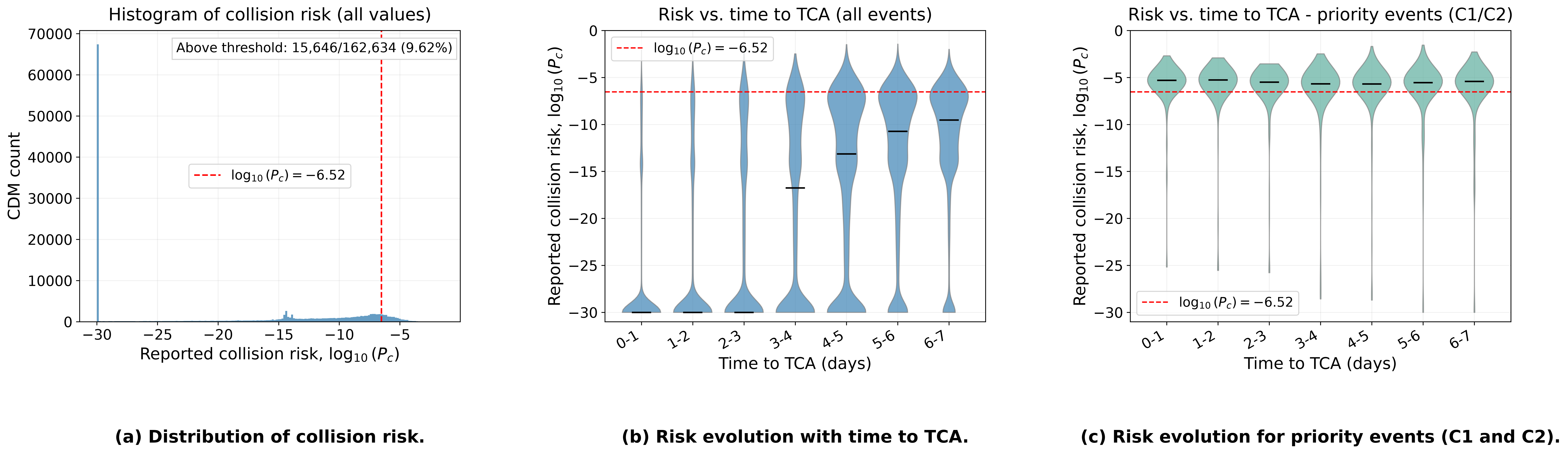}
    \caption{Exploratory analysis of the ESA conjunction dataset:
    (a) distribution of reported collision risk,
    (b) temporal risk distribution for all CDMs, and
    (c) temporal risk distribution for high-risk-profile events.}
    \label{fig:combined_subfigures}
\end{figure*}

Combining the two binary labels produces the four
operational decision states introduced in Table~\ref{tab:operational_categories}.
Table~\ref{tab:non_augmented_label_counts} summarizes
their distribution. Of the 12,189 conjunction events,
only 44 (0.361\%) and 122 (1.001\%) belong to C1
and C2, respectively, highlighting the severe class
imbalance associated with priority-event prediction. To examine the characteristics of the dataset, the
distribution and temporal evolution of collision risk
were investigated. The \texttt{risk} variable represents
the base-10 logarithm of $P_c$, such that a value of
approximately $-6.52$ corresponds to
$P_c=3\times10^{-7}$.
Figure~\ref{fig:combined_subfigures}(a) shows that more
than half of the CDMs report $\log_{10}(P_c) < -30$
($P_c < 10^{-30}$), while fewer than 10\% exceed
the threshold of $\log_{10}(P_c) = -6.52$
($P_c = 3\times10^{-7}$) adopted by
Starlink~\cite{spacex_gen1_gen2_2025}.
Figures~\ref{fig:combined_subfigures}(b) and (c)
compare the evolution of reported risk with time to
TCA. For the full dataset, risk generally decreases
as TCA approaches. In contrast, the distribution
for high-risk-profile events (C1 and C2) becomes
increasingly concentrated above the risk threshold,
while its lower tail diminishes. These differences
suggest that temporal CDM information may be useful
for distinguishing priority conjunction events.

\begin{table}[!t]
    \centering
    \caption{Distribution of operational decision labels
    in the original non-augmented dataset.}
    \label{tab:non_augmented_label_counts}

    \small
    \renewcommand{\arraystretch}{1.1}
    \setlength{\tabcolsep}{12pt}

    \begin{tabular}{lrrr}
        \toprule
        \textbf{Decision Label} &
        
        \textbf{Category} &
        \textbf{Events} &
        \textbf{Share (\%)} \\
        \midrule
        C1 & Go, good-track & 44     & 0.361 \\
        C2 & Go, bad-track & 122   & 1.001 \\
        C3 & No-go, bad-track & 5,231 & 42.916 \\
        C4 & No-go, good-track & 6,792 & 55.722 \\
        \midrule
        \textbf{Total} & \textbf{} &\textbf{12,189} & \textbf{100.000} \\
        \bottomrule
    \end{tabular}
\end{table}

\subsection{Event-Relative Temporal Sampling}
\label{sec:ttlu}

\begin{figure*}[!t]
    \centering
    \includegraphics[width=0.90\textwidth]
    {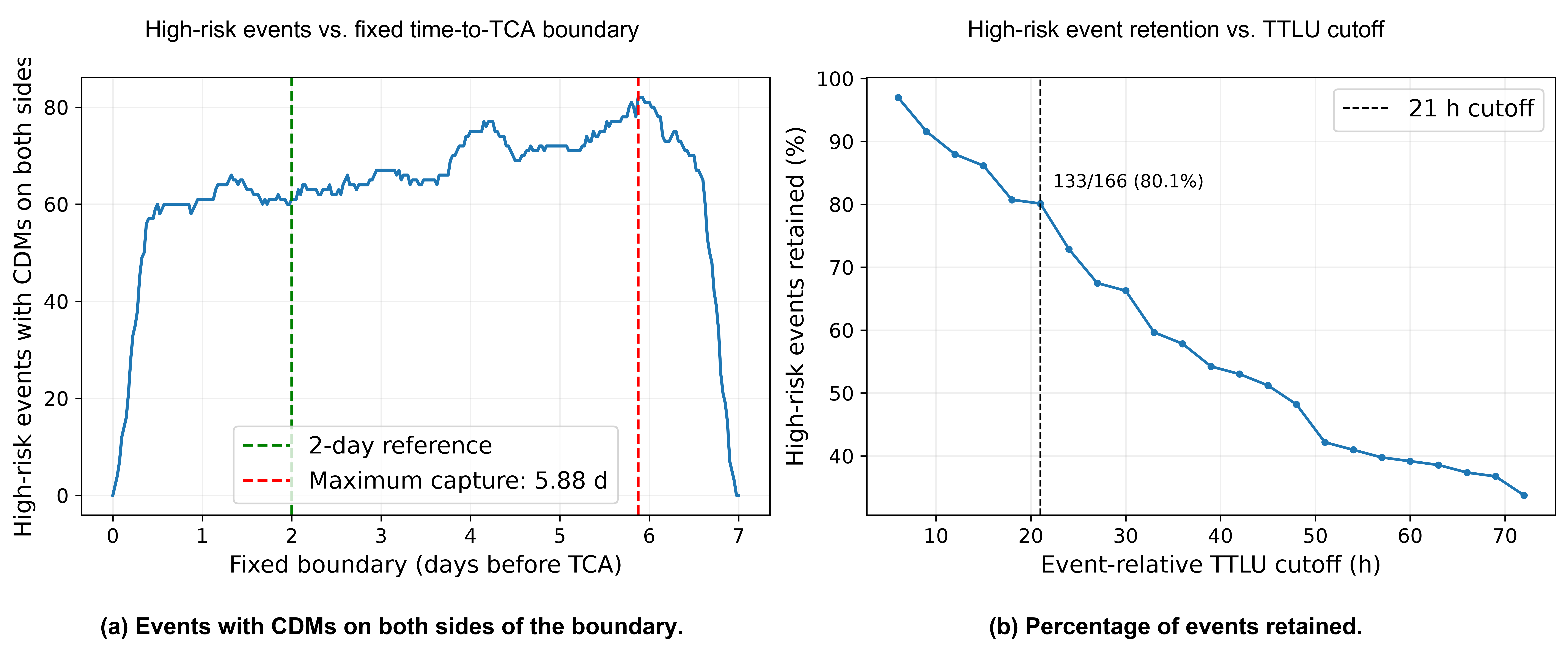}
    \caption{Comparison of temporal eligibility criteria for high-risk-profile conjunction events:
    (a) number of events with CDMs on both sides of a fixed time-to-TCA boundary, and
    (b) percentage of events retained under varying event-relative TTLU cutoffs.
    Dashed lines indicate the two-day reference, maximum-capture boundary,
    and selected 21-h TTLU cutoff.}
    \label{fig:priority_boundary_tllu}
\end{figure*}

The ESA challenge adopted a fixed time-to-TCA boundary,
requiring conjunction events to contain CDM updates on
both sides of a two-day threshold. However, the irregular
timing of CDM updates can substantially reduce the number
of usable high-risk events. As shown in
Fig.~\ref{fig:priority_boundary_tllu}(a), the two-day criterion
retains approximately 60 high-risk-profile events,
while maximum capture occurs at approximately 5.88 days
before TCA.

To reduce this loss while maintaining an explicit
early-prediction interval, an event-relative
\emph{time to last update} (TTLU) variable, expressed
in days, was introduced. TTLU is used as a temporal
sampling criterion to select earlier CDMs as model
inputs, while reserving the final CDM for retrospective
decision labeling. For CDM $i$ belonging to event $e$,
TTLU is defined as

\begin{equation}
    \mathrm{TTLU}_{e,i}
    =
    \mathrm{TTC}_{e,i}
    -
    \mathrm{TTC}_{e,f},
    \label{eq:ttlu}
\end{equation}

where $\mathrm{TTC}_{e,i}$ is the time to TCA of CDM
$i$, and $\mathrm{TTC}_{e,f}$ is the time to TCA
of the final CDM. The final CDM therefore has
$\mathrm{TTLU}=0$, while earlier updates have
positive TTLU values.

Figure~\ref{fig:priority_boundary_tllu}(b) shows that a
minimum TTLU threshold of 0.875 days (21 h)
retains 133 of the 166 high-risk-profile events
(80.1\%). This threshold was selected to provide
an early-prediction interval corresponding to
approximately three subsequent CDM updates,
while retaining the majority of priority events.
Accordingly, only CDMs satisfying

\begin{equation}
    \mathrm{TTLU}_{e,i}>0.875~\mathrm{days}
    \label{eq:ttlu_cutoff}
\end{equation}

were retained as candidate model inputs.

Unlike time to TCA, TTLU depends on the
retrospectively identified final CDM and is
therefore used only for temporal sampling,
not as a model predictor. This formulation
preserves a minimum 21-h prediction interval
relative to the final CDM while retaining
substantially more high-risk events than the
fixed two-day approach.

Following the application of the 21-h TTLU
criterion, 10,754 of the original 12,189
labeled conjunction events were retained
for subsequent model development.

\subsection{Class-Imbalance Management: Dataset Augmentation }
\label{sec:augmentation}

Despite the improved retention of priority events through TTLU-based sampling, the training population remains strongly imbalanced. Covariance-based data augmentation was therefore investigated to increase the representation of C1 and C2 events (see Table~\ref{tab:operational_categories}) without modifying the validation or external-test populations. The sensitivity analysis was conducted using the first cross-validation training fold, comprising 8,603 of the 10,754 TTLU-eligible development events.

Dataset augmentation was applied to eligible training CDMs with $\texttt{max\_risk\_estimate}>-6.52$, corresponding to $P_c>3.02\times10^{-7}$. For each augmented CDM, the reported risk was replaced by the original CDM's \texttt{max\_risk\_estimate}, while covariance-related $1\sigma$ features were scaled by $\sqrt{\texttt{max\_risk\_scaling}}$. This assumes that \texttt{max\_risk\_scaling} represents multiplicative covariance inflation applied symmetrically to both conjunction objects.

Although a larger scaling factor cap may generate additional
augmented samples, it does not necessarily improve
the relative representation of priority events.
To investigate this, the covariance-scaling factor
$s$ was evaluated under different upper bounds.
The resulting priority-event fraction, defined as
the proportion of C1 and C2 events among the
generated augmented samples, is summarized in
Table~\ref{tab:covaug_sensitivity}.

The priority-event fraction increased from 0.236 at $s<9$ to a maximum of 0.240 at $s<10$, before generally declining with further increases in the scaling cap. Accordingly, a 10$\times$ cap was selected to maximize the relative representation of priority events.

Table~\ref{tab:covaug_distribution} compares the decision-label distributions before and after augmentation. C1 events increased from 29 to 66 (127.6\%), while C2 events increased from 78 to 199 (155.1\%). Consequently, the combined priority-event fraction increased from 1.24\% to 2.86\%. These findings demonstrate improved minority-class representation, although this does not necessarily translate into better classification performance. The effect of augmentation is therefore evaluated alongside class weighting, replication, and model architecture in Section~\ref{sec:results}.

\begin{table*}[!t]
    \centering
    \caption{Sensitivity of covariance augmentation to the
    scaling factor cap and resulting priority-event representation.}
    \label{tab:covaug_sensitivity}

    \small
    \renewcommand{\arraystretch}{1.0}
    \setlength{\tabcolsep}{7pt}

    \begin{tabular}{c r r r r r c r}
        \toprule
        \textbf{Scaling factor cap} &
        \textbf{Augmented events} &
        \textbf{C1} &
        \textbf{C2} &
        \textbf{C3} &
        \textbf{C4} &
        \textbf{Priority event fraction} &
        \textbf{Labels changed} \\
        \midrule
        $s<9$  & 611 & 34 & 110 & 466 & 1 & 0.236 & 52 \\
        $s<10$ & 658 & 37 & 121 & 498 & 2 & 0.240 & 67 \\
        $s<11$ & 700 & 41 & 126 & 531 & 2 & 0.239 & 76 \\
        $s<12$ & 733 & 41 & 132 & 558 & 2 & 0.236 & 85 \\
        $s<13$ & 760 & 41 & 137 & 580 & 2 & 0.234 & 92 \\
        $s<14$ & 793 & 42 & 139 & 608 & 4 & 0.228 & 99 \\
        $s<15$ & 815 & 43 & 141 & 627 & 4 & 0.226 & 104 \\
        $s<16$ & 845 & 44 & 147 & 650 & 4 & 0.226 & 116 \\
        \bottomrule
    \end{tabular}
\end{table*}

\begin{table*}[!t]
    \centering
    \caption{Comparison of decision-label distributions
    before and after covariance augmentation.}
    \label{tab:covaug_distribution}

    \small
    \renewcommand{\arraystretch}{1.0}
    \setlength{\tabcolsep}{5pt}

    \begin{tabular}{c r r r r r r}
        \toprule
        \textbf{Decision Label} &
        \textbf{Original} &
        \textbf{Augmented} &
        \textbf{Absolute Change} &
        \textbf{Relative Change (\%)} &
        \textbf{Original (\%)} &
        \textbf{Augmented (\%)} \\
        \midrule
        C1 & 29   & 66   & 37  & 127.586 & 0.337  & 0.713 \\
        C2 & 78   & 199  & 121 & 155.128 & 0.907  & 2.149 \\
        C3 & 3392 & 3890 & 498 & 14.682  & 39.428 & 42.004 \\
        C4 & 5104 & 5106 & 2   & 0.039   & 59.328 & 55.134 \\
        \midrule
        \textbf{Total} &
        \textbf{8603} &
        \textbf{9261} &
        \textbf{658} &
        \textbf{7.648} &
        \textbf{100.000} &
        \textbf{100.000} \\
        \bottomrule
    \end{tabular}
\end{table*}

\subsection{Physics-Informed Feature Selection and Construction}
\label{sec:feature_construction}

Following temporal sampling and dataset augmentation, six feature families were
identified based on their physical and temporal roles:
1) collision risk, 2) state uncertainty, 3) covariance volume,
4) encounter geometry, 5) orbit-determination (OD) observation statistics,
and 6) orbital and temporal context. A total of 24 candidate
variables were subsequently selected and grouped within
these families, as summarized in
Table~\ref{tab:physics_feature_construction}.

Rather than applying identical summary statistics to
all variables, family-specific temporal aggregation was
used to construct the event-level representation.
Dynamic variables were represented by their latest
observable values and one additional evolution descriptor.
Changes between the earliest and latest eligible CDMs
were used for collision risk, encounter geometry, and
OD observation statistics, while state uncertainty and
covariance-volume variables were characterized using
temporal slopes obtained through first-order
least-squares regression.

Orbital and temporal contextual variables were
represented by their latest observable values.
Time to TCA was retained as a temporal predictor,
whereas TTLU was excluded because it depends
on the final CDM. The resulting procedure
produces 44 engineered candidate predictors,
which form the input representation for the
machine-learning classifiers.

\begin{table*}[!t]
    \centering
    \caption{Physics-informed feature families and temporal aggregation.}
    \label{tab:physics_feature_construction}

    \small
    \renewcommand{\arraystretch}{1.0}
    \setlength{\tabcolsep}{3pt}

    \begin{tabular}{l p{6.3cm} l c c}
        \toprule
        \textbf{Family} &
        \textbf{Variables} &
        \textbf{Summaries} &
        \textbf{Count} &
        \textbf{Features} \\
        \midrule

        1. Collision risk &
        Pc &
        Latest, delta & 1 & 2 \\

        2. State uncertainty &
        Mahalanobis distance,
        chaser and target positional uncertainty (RTN) &
        Latest, slope & 7 & 14 \\

        3. Covariance volume &
        Log-position covariance determinant
        (chaser, target) &
        Latest, slope & 2 & 4 \\

        4. Encounter geometry &
        Miss distance, relative speed,
        relative position and velocity vectors (RTN) &
        Latest, delta & 8 & 16 \\

        5. OD observation statistics &
        Chaser and target observations used &
        Latest, delta & 2 & 4 \\

        6. Orbital / temporal context &
        Chaser and target inclination,
        inclination difference, time to TCA &
        Latest & 4 & 4 \\

        \midrule
        \textbf{Total} & & & \textbf{24} & \textbf{44} \\
        \bottomrule
    \end{tabular}
\end{table*}

\section{Machine-Learning Methodology for MuDS-SCA}
\label{sec:methodology}

Having established operational decision labels, temporal sampling strategy, and physics-informed feature representation in Section~\ref{sec:dataset}, the next step is to determine how these inputs can be used to predict future conjunction decision states. The proposed framework investigates both
single-head and dual-head classification architectures. The single-head architecture directly predicts the four operational decision states, while the dual-head architecture separately predicts conjunction risk and tracking quality. Given the limited number of priority events in the dataset, particular attention is also given to class-imbalance management, model evaluation, and the selection of suitable operating thresholds.

\subsection{Classification Architectures}
\label{sec:Classification Architectures}

Two classification architectures were investigated
to assess how the four operational decision states
could be learned from the engineered event-level
features. Both architectures use the same input
representation but differ in how the final decision
is predicted.

\subsubsection{Single-Head Model Architecture}
\label{sec:single_model_architecture}

The single-head architecture uses a multiclass
classifier to directly predict one of the four
operational decision states, C1--C4 (see Table~\ref{tab:operational_categories}). The model
learns the relationship between the input features
and the combined risk-profile and tracking-quality
labels without explicitly separating the two
classification tasks.

\subsubsection{Dual-Head Model Architecture}
\label{sec:dual_model_architecture}

The dual-head architecture separates the prediction
into two binary classification tasks. The risk-profile
head predicts whether a conjunction has a high-risk
(Go = 1) or low-risk (No-go = 0) profile, while the
tracking-quality head predicts whether the tracking
information is sufficient (Good-track = 0) or
insufficient (Bad-track = 1). The resulting binary
outputs, $[1,0]$, $[1,1]$, $[0,1]$, and $[0,0]$,
correspond to C1, C2, C3, and C4, respectively,
according to the decision framework in
Table~\ref{tab:operational_categories}.

This formulation allows the risk profile and
tracking quality to be independently assessed 
before combining their predictions into a
four-state operational decision. The relative
performance of the two architectures is
evaluated in Section~\ref{sec:results}.

\subsection{Candidate Classifiers}
\label{sec:candidate_models}

Following the formulation of the two model
architectures, five candidate classifiers were
selected to evaluate different approaches to
conjunction decision-state prediction.
Additional class-imbalance management strategies
were considered to improve the learning of
rare priority events during model training.

Five candidate classifiers were evaluated: 1. Logistic Regression (LogReg), 2. Histogram-based Gradient Boosting Machine (HistGBM), 3. Light Gradient Boosting Machine (LightGBM), 4. Balanced Random Forest (BRF), and 5. Explainable Boosting Machine (EBM). These models represent linear classification, nonlinear gradient boosting, imbalance-aware ensembles, and intrinsically interpretable learning.

LogReg was included as a linear benchmark to assess whether the engineered features could distinguish operational decision states using simple decision boundaries~\cite{hosmer2000applied}. HistGBM and LightGBM were selected to capture nonlinear and threshold-dependent relationships among conjunction parameters~\cite{ke2017lightgbm}. BRF was included for its internal class-balancing mechanism, which is particularly relevant to the severe imbalance between priority and non-priority events~\cite{BRF}.

EBM was selected for its combination of nonlinear predictive capability and intrinsic interpretability. Its additive structure enables feature contributions to be examined directly through learned response functions, providing insight into the factors influencing individual conjunction predictions. Previous applications to highly imbalanced classification problems, including credit card fraud detection, further motivated its inclusion~\cite{interpretml}.

To focus the comparison on the proposed decision-support framework rather than extensive model-specific tuning, fixed model configurations were adopted. Table~\ref{tab:model_configuration} summarizes the selected hyperparameters, with remaining parameters retained at their implementation defaults unless required for reproducibility.

\begin{table}[!t]
    \centering
    \caption{Fixed model configurations used for
    development experiments.}
    \label{tab:model_configuration}
    \footnotesize
    \renewcommand{\arraystretch}{1.1}
    \setlength{\tabcolsep}{3pt}
    \begin{tabular}{lll}
        \toprule
        \textbf{Model} & \textbf{Parameter} &
        \textbf{Value} \\
        \midrule
        HistGBM & Learning rate & 0.05 \\
        LightGBM & Learning rate & 0.05 \\
        BRF & Number of trees & 250 \\
        EBM & Learning rate & 0.02 \\
            & Maximum leaves & 3 \\
            & Outer bags & 8 \\
            & Inner bags & 0 \\
            & Interactions & 0 \\
        \bottomrule
    \end{tabular}
\end{table}

\subsection{Class-Imbalance Management: Weighting and Replication}
\label{sec:class_imbalance}

As established in Section~\ref{sec:dataset}, the operational decision labels are heavily imbalanced, with C1 and C2 representing only a small fraction of the available conjunction events. This creates a challenge for conventional classification models, which may achieve high overall accuracy by favoring the majority classes while failing to identify the events of greatest operational interest.

Although covariance augmentation increases the representation of priority events, additional training-level interventions may still be necessary. Two approaches were therefore considered: controlled random oversampling \cite{batista2004study} and power-based class weighting \cite{cui2019class}. Both were applied exclusively within the training folds, leaving validation and external-test populations unchanged.

Controlled random oversampling was used to increase the representation of C1 and C2 events through replication of existing training samples. Replication multipliers from Rep1$\times$ to Rep10$\times$ were investigated, allowing the extent of oversampling to be selected independently for each classifier. This was preferred over imposing a common replication multiplier because different model families may respond differently to changes in the minority-class distribution.

For models supporting external sample weighting, a power-based class-weighting policy was introduced. The weight assigned to a training sample belonging to class $c$ is defined as

\begin{equation}
    w_c =
    \left(
        \frac{N}{K n_c}
    \right)^{\alpha},
    \label{eq:power_weighting}
\end{equation}

where $N$ is the number of training samples, $K$ is the number of classes, $n_c$ is the number of samples belonging to class $c$, and $\alpha$ is the power-weighting exponent.

Unlike conventional inverse-frequency weighting, which corresponds to $\alpha=1$, the fractional exponent allows the influence of minority classes to be moderated. This is useful in the present application because excessive weighting may improve the detection of priority events while also increasing false alarms or reducing performance across the remaining decision states.

Class weights were calculated from the corresponding training population after augmentation and replication. For the dual-head architecture, the weights were computed separately for the risk-profile and tracking-quality tasks, reflecting the different class distributions associated with each prediction head.

Power-based weighting was applied to LogReg, HistGBM, LightGBM, and EBM. BRF, in contrast, relied on its internal class-balancing mechanism without additional external sample weights, avoiding the simultaneous application of two separate balancing procedures.

Controlled replication was also preferred over synthetic oversampling methods such as SMOTE. Although SMOTE is commonly used for imbalanced classification, interpolating between conjunction feature vectors may generate combinations that do not preserve the physical relationships between collision probability, encounter geometry, and covariance uncertainty. Replication retains the original feature relationships, while the separate covariance-augmentation procedure provides additional training representations under the assumptions defined in Section~\ref{sec:dataset}.

The effects of weighting and replication are evaluated in Section~\ref{sec:results}  to determine whether these interventions improve priority-event detection without unnecessarily compromising overall classification performance.

\subsection{Evaluation Metrics and Benchmarking}
\label{sec:evaluation_metrics}

Given the severe class imbalance and unequal operational
consequences of classification errors, three complementary
metrics were adopted: Priority $F_2$, C1 Recall, and
Macro-$F_1$. Priority $F_2$ evaluates binary priority-event
detection, grouping C1/C2 as positive and C3/C4 as negative.
C1 Recall assesses the identification of critical conjunctions,
while Macro-$F_1$ measures classification performance
across all four decision states.

Following the recall-oriented evaluation adopted in the
ESA Collision Avoidance Challenge~\cite{ESA_challenge},
the present study introduces the Operational Classification
Score (OCS3), combining the three metrics with study-defined
weights to emphasize priority-event detection while retaining
sensitivity to C1 identification and overall classification
performance:

\begin{equation}
\boxed{
    \mathrm{OCS3}
    =
    0.50F_{2,\mathrm{priority}}
    +
    0.25R_{C1}
    +
    0.25F_{1,\mathrm{macro}}
}
\label{eq:ocs3}
\end{equation}

While OCS3 serves as the primary criterion for
model and decision-policy selection, two additional
metrics were considered to examine operational
decision utility and the severity of classification
errors. Net benefit (NB) was used to assess the decision
utility of identifying priority conjunction events. Following Yuan and
Wang~\cite{yuan}, NB is defined as

\begin{equation}
\mathrm{NB}(p_t)
=
\frac{\mathrm{TP}}{N}
-
\frac{\mathrm{FP}}{N}
\frac{p_t}{1-p_t},
\label{eq:net_benefit}
\end{equation}

where TP and FP represent correctly and incorrectly
identified priority events (C1/C2), respectively, and
$N$ is the number of evaluated conjunction events.

While NB evaluates binary priority-event detection,
the Asymmetric Decision-state Misclassification Cost
(ADMC) was introduced to assess the severity of
classification errors across the four operational
decision states.

\begin{equation}
\mathbf{C}=
\begin{bmatrix}
0 & 2 & 3 & 4\\
1 & 0 & 2 & 3\\
2 & 1 & 0 & 2\\
3 & 2 & 1 & 0
\end{bmatrix},
\label{eq:admc_matrix}
\end{equation}

where rows and columns correspond to the reference
and predicted decision states C1--C4, respectively.
The average misclassification cost is computed as

\begin{equation}
\mathrm{ADMC}
=
\frac{1}{N}
\sum_{i=1}^{N} C_{y_i,\hat{y}_i},
\label{eq:admc}
\end{equation}

where $N$ is the number of evaluated conjunction events.
The asymmetric penalties assign greater costs to
underestimating operational priority than to
overestimating it. Both NB and ADMC were retained
as supplementary evaluation metrics rather than
optimization objectives.

Using these evaluation metrics, two benchmarking
tasks were established. First, binary priority-event
detection was compared against a collision-probability-only
last-reported-risk (LRP) baseline using
$P_c>3\times10^{-7}$, with Priority $F_2$ as the
common metric. Second, four-state classification
was evaluated against the full LRP baseline using
OCS3, with NB and ADMC providing supplementary
measures of decision utility and classification
error severity, respectively.

\subsection{Decision-Policy Optimization}
\label{sec:decision_policy}

Having established the evaluation criteria, the next
step is to develop suitable operating policies for
the retained classifiers. For the dual-head architecture,
this involves selecting model-specific decision thresholds
to convert the risk-profile and tracking-quality
class-probability estimates into binary decisions.
Following model screening, policy development proceeded
through three stages using development-only out-of-fold
(OOF) predictions: power-weighting selection,
model-specific priority-event replication, and
decision-threshold optimization.

The power-weighting exponent was evaluated over
$\alpha\in\{0.25,0.30,0.35,0.40,0.45,0.50\}$,
followed by priority-event replication over
Rep1$\times$--Rep10$\times$. To avoid pursuing marginal
performance gains, configurations achieving at least
97.5\% of the maximum observed OCS3 were considered
near-optimal. The selected weighting and replication
policies were then fixed before decision-threshold
optimization.

In the dual-head architecture, each classifier produces
two class-probability estimates: $p_{\mathrm{risk}}=P(r=1)$ for the
high-risk profile and $p_{\mathrm{tracking}}=P(t=1)$
for poor tracking quality. These estimates are
converted into binary decisions using separate
operating thresholds:

\begin{equation}
\begin{aligned}
\hat{r}
&=
\mathbb{I}
\left(p_{\mathrm{risk}}\geq\tau_{\mathrm{risk}}\right),\\
\hat{t}
&=
\mathbb{I}
\left(p_{\mathrm{tracking}}\geq\tau_{\mathrm{tracking}}\right),
\end{aligned}
\label{eq:dual_head_thresholds}
\end{equation}

where $\tau_{\mathrm{risk}}$ and
$\tau_{\mathrm{tracking}}$ denote the risk-profile
and tracking-quality thresholds, respectively.
The resulting binary decisions are combined to
produce the final C1--C4 classification.

The risk threshold determines whether an event is
assigned a Go or No-go profile, while the tracking
threshold distinguishes Good-track from Bad-track.
Lowering the risk threshold increases the number
of events classified as Go, potentially improving
priority-event recall at the expense of additional
false alarms. Similarly, adjusting the tracking
threshold changes the distinction between C1 and C2
for Go events, and between C3 and C4 for No-go events.
This allows the two aspects of conjunction assessment
to be controlled separately.

The conventional threshold pair $(0.5,0.5)$ was
retained as a reference. Model-specific thresholds
were selected by maximizing development OOF OCS3
through a coarse search at increments of 0.10,
followed by local refinement at increments of
0.01 within $\pm0.10$ of the selected coarse
region.

The selected weighting, replication, and operating-threshold policies, together with their sensitivity
analyses, are presented in Section~\ref{sec:results}.

\subsection{Model Interpretability}
\label{sec:explainability_methodology}

In addition to evaluating classification performance,
the proposed framework investigates whether individual
conjunction decisions can be explained using physically
meaningful CDM features. EBM is particularly suited
to this purpose because its additive structure allows
feature contributions to be examined directly,
without requiring post-hoc explanation methods.

For either binary head $h\in\{r,t\}$, the fitted EBM
score is expressed as

\begin{equation}
    s_h(\mathbf{x})
    =
    \beta_{0,h}
    +
    \sum_j f_{j,h}(\mathbf{x}),
    \qquad
    p_h
    =
    \frac{1}{1+\exp[-s_h(\mathbf{x})]}.
    \label{eq:ebm_additive_trace}
\end{equation}

where $\beta_{0,h}$ is the intercept and
$f_{j,h}(\mathbf{x})$ represents the contribution
of feature $j$ to the corresponding prediction
score. The resulting class-probability estimates
are compared with the model-specific thresholds
introduced in Section~\ref{sec:decision_policy}
and mapped to the four operational decision states.

Interpretability is examined at two levels.
Global feature importance and native response
functions are used to identify influential
predictors and their learned relationships.
At the event level, individual feature
contributions are examined to reconstruct
the risk-profile and tracking-quality decisions,
including cases where EBM disagrees with the
LRP baseline or fails to identify a critical
conjunction.

These explanations describe the fitted model's
behavior rather than establishing physical
causation. Their operational value is assessed
through the case studies presented in
Section~\ref{sec:ebm_explainability_results}.

\section{Evaluation of Machine Learning Models for MuDS-SCA}
\label{sec:results}

This section evaluates the proposed MuDS-SCA framework through ML model
screening, class-imbalance sensitivity, and comparisons of
single- and dual-head classification. 
The selected models are subsequently evaluated
on the external-test dataset provided by the
ESA Collision Avoidance Challenge~\cite{thomas_uriot_2021_4463683}
to assess their classification performance and
generalization against the LRP baseline.

\subsection{Model Screening and Covariance Augmentation}
\label{sec:model_screening_results}

The first stage of evaluation examines how the five candidate
classifiers respond to covariance augmentation and additional
priority-event replication. Using development out-of-fold (OOF)
predictions, three training conditions were considered:
baseline, covariance augmentation (CovAug), and covariance
augmentation with fivefold priority-event replication
(CovAug + Rep5$\times$). Table~\ref{tab:model_screening}
compares the resulting classification performance, ranked
by descending Operational Classification Score (OCS3).

Covariance augmentation improved OCS3 across all five
classifiers, although the extent of improvement differed
considerably. LightGBM recorded the largest increase,
from 0.447 to 0.528, followed by LogReg, which improved
from 0.456 to 0.525. HistGBM improved from 0.421 to
0.478, while BRF and EBM increased from 0.546 to 0.594
and from 0.498 to 0.540, respectively. These results
suggest that covariance augmentation provides useful
additional training representations across the candidate
models.

However, the same improvement was not consistently
observed when priority events were replicated fivefold.
BRF achieved a further increase in OCS3 to 0.644,
while LightGBM improved to 0.611. In contrast, EBM
declined from 0.540 to 0.474. For BRF, the improvement
in Priority $F_2$ and Macro-$F_1$ was accompanied by
a reduction in C1 Recall from 0.806 to 0.667.
These differences suggest that a uniform replication
strategy may not be appropriate across classifiers,
motivating model-specific replication policies.

Based on these findings, BRF, LightGBM, and EBM were
retained for subsequent development. BRF achieved the
strongest screening performance, LightGBM provided a
competitive gradient-boosting alternative, and EBM
demonstrated comparatively strong performance without
requiring additional priority-event replication.
The inclusion of EBM was primarily motivated by its
intrinsically interpretable structure, which is
particularly relevant to operational conjunction
decision support.

\begin{table*}[!t]
    \centering
    \caption{Development OOF performance of five candidate
    classifiers under baseline, covariance augmentation
    (CovAug), and fivefold replication
    (CovAug + Rep5$\times$) conditions.}
    \label{tab:model_screening}

    \small
    \renewcommand{\arraystretch}{1.0}
    \setlength{\tabcolsep}{6pt}

    \begin{tabular}{l l c c c c c}
        \toprule
        \textbf{Model} &
        \textbf{Condition} &
        \textbf{C1 Recall} &
        \textbf{Priority $F_2$} &
        \textbf{Macro-$F_1$} &
        \textbf{OCS3} &
        \textbf{ADMC} \\
        \midrule

        BRF      & CovAug + Rep5$\times$ & 0.667 & 0.641 & 0.626 & 0.644 & 0.225 \\
        LightGBM & CovAug + Rep5$\times$ & 0.528 & 0.624 & 0.670 & 0.611 & 0.211 \\
        HistGBM  & CovAug + Rep5$\times$ & 0.500 & 0.614 & 0.671 & 0.600 & 0.211 \\
        BRF      & CovAug              & 0.806 & 0.510 & 0.549 & 0.594 & 0.283 \\
        LogReg   & CovAug + Rep5$\times$ & 0.667 & 0.538 & 0.543 & 0.571 & 0.316 \\
        BRF      & Baseline            & 0.806 & 0.436 & 0.506 & 0.546 & 0.331 \\
        EBM      & CovAug              & 0.389 & 0.563 & 0.645 & 0.540 & 0.223 \\
        LightGBM & CovAug              & 0.361 & 0.549 & 0.654 & 0.528 & 0.211 \\
        LogReg   & CovAug              & 0.444 & 0.540 & 0.574 & 0.525 & 0.293 \\
        EBM      & Baseline            & 0.306 & 0.524 & 0.639 & 0.498 & 0.223 \\
        HistGBM  & CovAug              & 0.278 & 0.499 & 0.635 & 0.478 & 0.205 \\
        EBM      & CovAug + Rep5$\times$ & 0.278 & 0.499 & 0.619 & 0.474 & 0.221 \\
        LogReg   & Baseline            & 0.306 & 0.472 & 0.574 & 0.456 & 0.291 \\
        LightGBM & Baseline            & 0.222 & 0.466 & 0.632 & 0.447 & 0.206 \\
        HistGBM  & Baseline            & 0.194 & 0.437 & 0.617 & 0.421 & 0.206 \\

        \bottomrule
    \end{tabular}
\end{table*}

\subsection{Class-Imbalance Management Sensitivity}
\label{sec:imbalance_sensitivity}

\begin{figure*}[!t]
    \centering

    \begin{subfigure}[t]{0.48\textwidth}
        \centering
        \includegraphics[width=\linewidth]
        {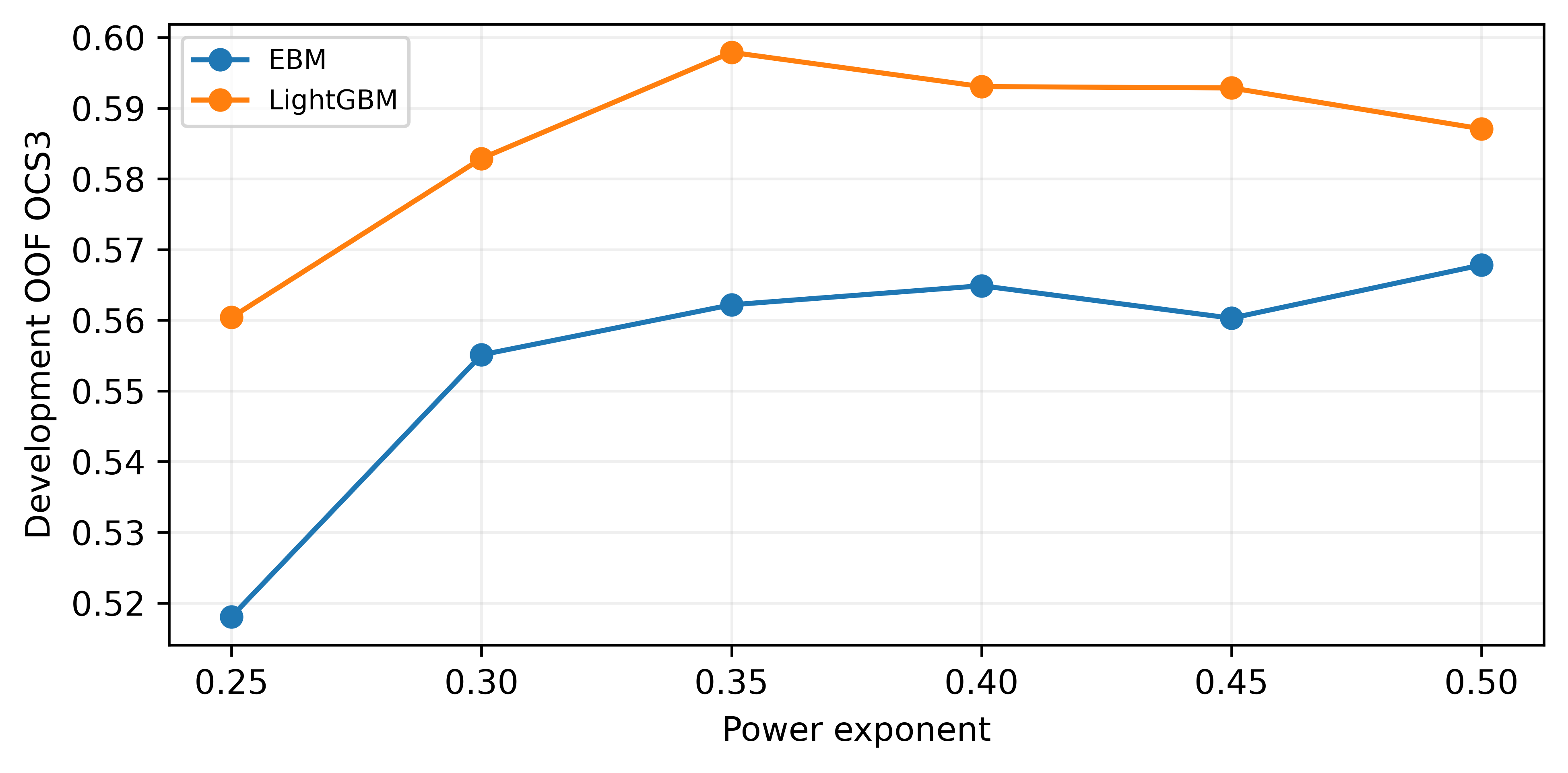}
        \caption{Power-weighting sensitivity.}
        \label{fig:power_weight_sensitivity}
    \end{subfigure}
    \hfill
    \begin{subfigure}[t]{0.48\textwidth}
        \centering
        \includegraphics[width=\linewidth]
        {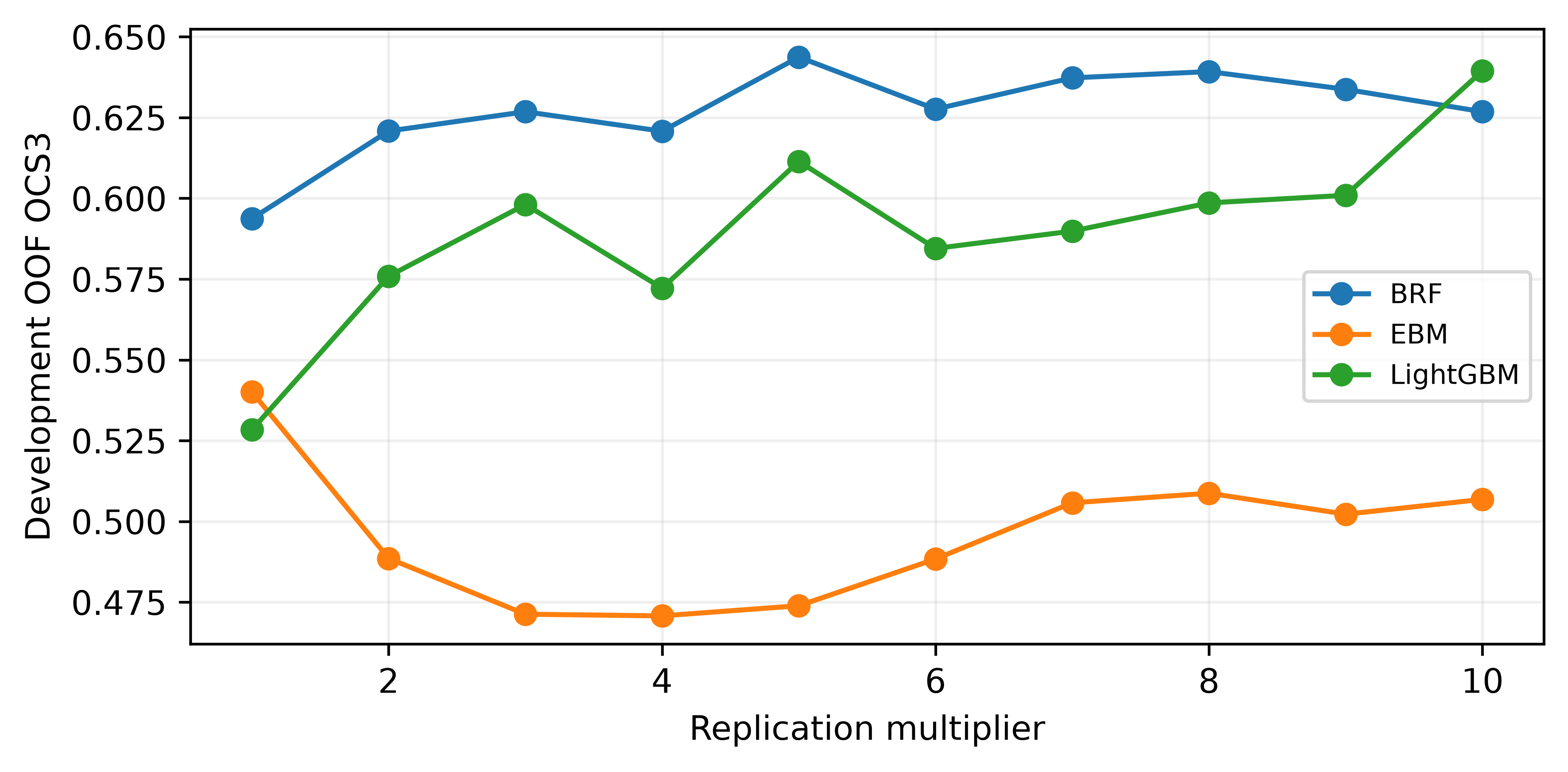}
        \caption{Replication sensitivity.}
        \label{fig:replication_sensitivity}
    \end{subfigure}

    \caption{Development OOF OCS3 sensitivity to
    (a) the power-weighting exponent and
    (b) model-specific priority-event replication.}
    \label{fig:imbalance_sensitivity}
\end{figure*}

Following model screening, the effects of power-based
class weighting and priority-event replication were
further investigated for the retained classifiers.
Figure~\ref{fig:power_weight_sensitivity} shows the
sensitivity of OCS3 to the power-weighting exponent.
Based on the near-optimality criterion, a common
exponent of $\alpha=0.30$ was selected for applicable
models. This provides a consistent weighting policy
while avoiding additional weighting for marginal
performance gains.

In contrast, the effect of priority-event replication
varied across classifiers, as shown in
Fig.~\ref{fig:replication_sensitivity}.
The selected configurations were Rep5$\times$ for BRF,
Rep1$\times$ for EBM, and Rep10$\times$ for LightGBM.
Notably, EBM achieved near-optimal performance without
additional replication, whereas BRF and LightGBM
benefited from increased priority-event representation.
These results support the adoption of model-specific
replication policies for subsequent architecture
and decision-threshold evaluations.

\subsection{Classification Architecture Comparison}
\label{sec:architecture_comparison}

Following the selection of model-specific weighting
and replication policies, the retained classifiers
were evaluated under three configurations:
single-head architecture (Single),
dual-head architecture with
thresholds of 0.5 (Dual), and dual-head architecture
with optimized thresholds (Dual-optimized).
Table~\ref{tab:architecture_comparison}
presents the comparison.

Even without threshold optimization, the dual-head
architecture improved OCS3 across all three retained
models. BRF recorded an increase of 0.045, while
EBM and LightGBM improved by 0.015 and 0.003,
respectively. Further improvements were obtained
after optimizing the risk-profile and tracking-quality
thresholds, with OCS3 reaching 0.697 for BRF,
0.660 for EBM, and 0.658 for LightGBM.
BRF and EBM achieved a C1 Recall of 0.806,
while LightGBM reached 0.722 under their
respective optimized configurations.

These results suggest that conjunction criticality
and tracking quality can be better addressed as
separate prediction tasks within the proposed
framework. Rather than requiring a single classifier
to learn the combined four-state decision directly,
the dual-head formulation allows each model to
distinguish between conjunction risk and the quality
of the supporting tracking information. The
improvement across all three models supports
the adoption of the dual-head architecture for
external-test evaluation.

\begin{table*}[!t]
    \centering
    \caption{Development OOF performance comparison
    of single-head, dual-head, and threshold-optimized
    dual-head architecture}
    \label{tab:architecture_comparison}

    \small
    \renewcommand{\arraystretch}{1.0}
    \setlength{\tabcolsep}{5pt}

    \begin{tabular}{l l c c c c c c c}
        \toprule
        \textbf{Model} &
        \textbf{Architecture} &
        \textbf{Thresholds} &
        \textbf{Rep.} &
        \textbf{C1 Recall} &
        \textbf{Priority $F_2$} &
        \textbf{Macro-$F_1$} &
        \textbf{OCS3} &
        \textbf{ADMC} \\
        \midrule

        BRF      & Single & Native & 5
        & 0.667 & 0.641 & 0.626 & 0.644 & 0.225 \\

        EBM      & Single & Native & 1
        & 0.389 & 0.563 & 0.645 & 0.540 & 0.223 \\

        LightGBM & Single & Native & 10
        & 0.583 & 0.653 & 0.669 & 0.639 & 0.214 \\

        \midrule

        BRF      & Dual & 0.50/0.50 & 5
        & 0.722 & 0.677 & 0.681 & 0.689 & 0.194 \\

        EBM      & Dual & 0.50/0.50 & 1
        & 0.417 & 0.578 & 0.649 & 0.555 & 0.221 \\

        LightGBM & Dual & 0.50/0.50 & 10
        & 0.639 & 0.642 & 0.645 & 0.642 & 0.227 \\

        \midrule

        BRF      & Dual-optimized & 0.50/0.79 & 5
        & 0.806 & 0.677 & 0.627 & 0.697 & 0.363 \\

        EBM      & Dual-optimized & 0.17/0.78 & 1
        & 0.806 & 0.627 & 0.582 & 0.660 & 0.360 \\

        LightGBM & Dual-optimized & 0.48/0.77 & 10
        & 0.722 & 0.650 & 0.609 & 0.658 & 0.356 \\

        \bottomrule
    \end{tabular}
\end{table*}

\subsection{Dual-Head Decision-Threshold Optimization}
\label{sec:threshold_results}

While the dual-head architecture improved classification
performance, the conventional probability threshold of
0.5 may not provide the most suitable operating point
for conjunction decision support. This is particularly
relevant to the risk-profile prediction task, where
missing a critical conjunction can carry greater
operational consequences than unnecessarily prioritizing
an event for further assessment.

\begin{figure}[!t]
    \centering
    \includegraphics[
        width=\linewidth,
        keepaspectratio
    ]{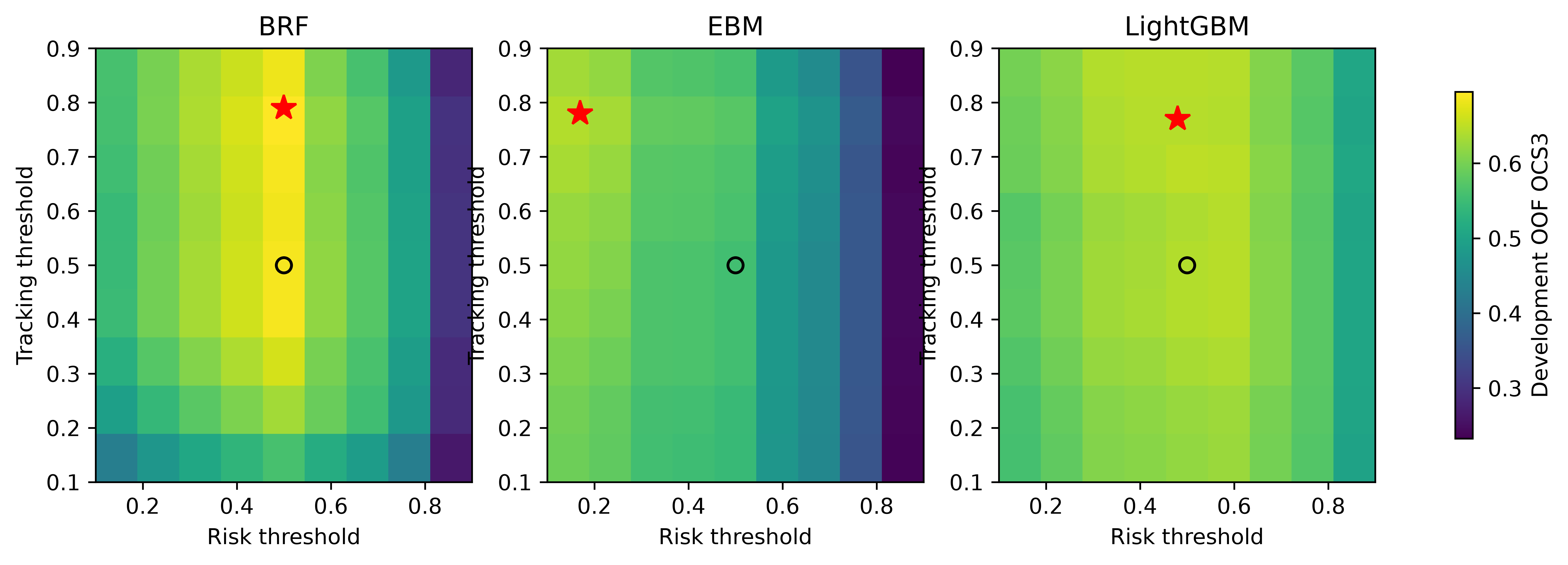}
    \caption{Development OOF OCS3 response surfaces
    for BRF, EBM, and LightGBM across risk-profile
    and tracking-quality decision thresholds.
    Open circles indicate the conventional
    $(0.5,0.5)$ thresholds, while red stars
    denote the selected model-specific operating points.}
    \label{fig:threshold_surface}
\end{figure}

To examine this, the sensitivity of OCS3 to the
risk-profile and tracking-quality thresholds was
evaluated using development OOF predictions.
Figure~\ref{fig:threshold_surface} presents the
resulting response surfaces for BRF, EBM, and
LightGBM, together with the conventional $(0.5,0.5)$
threshold pair and the selected model-specific
operating points.

The response surfaces show that the three classifiers
respond differently to threshold selection. BRF and
LightGBM favor risk thresholds near 0.50, whereas
EBM favors a substantially lower threshold.
Across all three models, OCS3 is generally more
sensitive to changes in the risk-profile threshold
than the tracking-quality threshold. The relatively
broad regions of high performance also suggest that
the selected operating points are not confined to
isolated peaks in the response surfaces.

Based on these results, the selected risk and tracking
threshold pairs were $(0.50,0.79)$ for BRF,
$(0.17,0.78)$ for EBM, and $(0.48,0.77)$ for
LightGBM. EBM's lower risk threshold is consistent
with placing greater emphasis on identifying priority
conjunction events. The differences between the
selected threshold pairs reinforce the need for
model-specific operating policies rather than
imposing common thresholds across all classifiers.

\subsection{Development-to-External Performance Comparison}
\label{sec:generalization_results}

The improvements observed during development are
only meaningful if the selected models can maintain
comparable performance on previously unseen conjunction
events. To assess this, the development OOF and
external-test OCS3 scores were compared after the
model configurations and decision policies had
been frozen.

As shown in Table~\ref{tab:ocs3_generalization},
all three classifiers maintained broadly comparable
performance across the development and external-test
populations, with OCS3 differences ranging from
$-0.029$ to $+0.032$. BRF experienced a reduction of 0.029, while
LightGBM and EBM improved by 0.032 and 0.031,
respectively.

The limited variation between development and
external-test performance is encouraging. EBM's improvement is also noteworthy,
although further testing using independent conjunction
datasets remains necessary to assess broader
generalization across different operational
environments and tracking conditions.

\begin{table}[!t]
    \centering
    \caption{Development-to-external generalization of OCS3.}
    \label{tab:ocs3_generalization}

    \small
    \renewcommand{\arraystretch}{1.1}
    \setlength{\tabcolsep}{5pt}

    \begin{tabular}{l c c c}
        \toprule
        \textbf{Model} &
        \textbf{Development OOF} &
        \textbf{External Test} &
        \textbf{Difference} \\
        \midrule

        BRF      & 0.697 & 0.668 & $-0.029$ \\
        LightGBM & 0.658 & 0.690 & $+0.032$ \\
        EBM      & 0.660 & 0.691 & $+0.031$ \\

        \bottomrule
    \end{tabular}
\end{table}

\subsection{External-Test Performance and Baseline Comparison}
\label{sec:external_results}

Having established that the selected classifiers maintained
comparable performance between development and external
evaluation, the final comparison examines their ability
to improve conjunction decision support relative to
last-reported-risk prediction (LRP). All model
configurations, replication policies, and decision
thresholds were frozen prior to external-test evaluation.

Two benchmarking tasks were performed.
The first evaluates binary priority-event detection
against a collision-probability-only LRP baseline,
while the second evaluates four-state operational
classification against the full LRP baseline.

\subsubsection{Binary Priority-Event Detection}

To assess the limitations of collision-probability-only
screening, the reference decision states were grouped
into priority (C1/C2) and non-priority (C3/C4) events.
Without tracking-quality information, the Pc-only LRP
baseline was formulated as a binary maneuver/no-maneuver
screening approach, assigning maneuver consideration
when the reported $P_c$ exceeds $3\times10^{-7}$
and no-maneuver consideration otherwise.

As shown in Table~\ref{tab:binary_performance},
the Pc-only baseline achieved a Priority $F_2$ of
0.632, with a recall of 0.835 and precision of
0.321. Although it identified most priority events,
it also generated 161 false alarms, highlighting
the limitations of relying on Pc-only for conjunction screening.

The retained classifiers achieved higher Priority
$F_2$ scores, ranging from 0.714 to 0.734.
These results indicate that the proposed
physics-informed classification framework can
improve the balance between priority-event detection
and unnecessary false alarms relative to Pc-only screening.


\begin{table}[!htbp]
    \centering
    \caption{External-test binary priority-event detection
    performance against the collision-probability-only
    LRP baseline.}
    \label{tab:binary_performance}
    \small
    \begin{tabular}{lccc}
        \toprule
        \textbf{Model} &
        \textbf{Precision} &
        \textbf{Recall} &
        \textbf{Priority $F_2$} \\
        \midrule
        EBM           & 0.510 & 0.824 & 0.734 \\
        LightGBM      & 0.549 & 0.802 & 0.734 \\
        BRF           & 0.638 & 0.736 & 0.714 \\
        LRP (Pc-only) & 0.321 & 0.835 & 0.632 \\
        \bottomrule
    \end{tabular}
\end{table}

\subsubsection{Four-State Operational Classification}

Having compared the classifiers against the
collision-probability-only baseline, the second
evaluation considers their ability to distinguish
the four operational decision states. Unlike binary
priority-event detection, this assessment incorporates
tracking quality and evaluates the resulting C1--C4
classifications against the full last-reported-risk
prediction (LRP) baseline.

Performance was assessed using C1 Recall,
Priority $F_2$, Macro-$F_1$, OCS3, and the
Asymmetric Decision-state Misclassification
Cost (ADMC) and net benefit (NB).

The results in Table~\ref{tab:external_performance}
show that all three classifiers outperformed LRP
in terms of OCS3. Among them, EBM achieved the
highest score of 0.691, narrowly ahead of
LightGBM at 0.690 and BRF at 0.668, compared
with 0.605 for LRP. EBM also achieved the
highest C1 Recall of 0.738, compared with
0.690 for BRF and LightGBM and 0.429 for LRP.
All three classifiers reduced ADMC relative
to LRP, indicating fewer or less severe
operational classification errors under
the study-defined cost structure.

\begin{figure*}[htbp]
    \centering
    \includegraphics[width=0.95\textwidth]
    {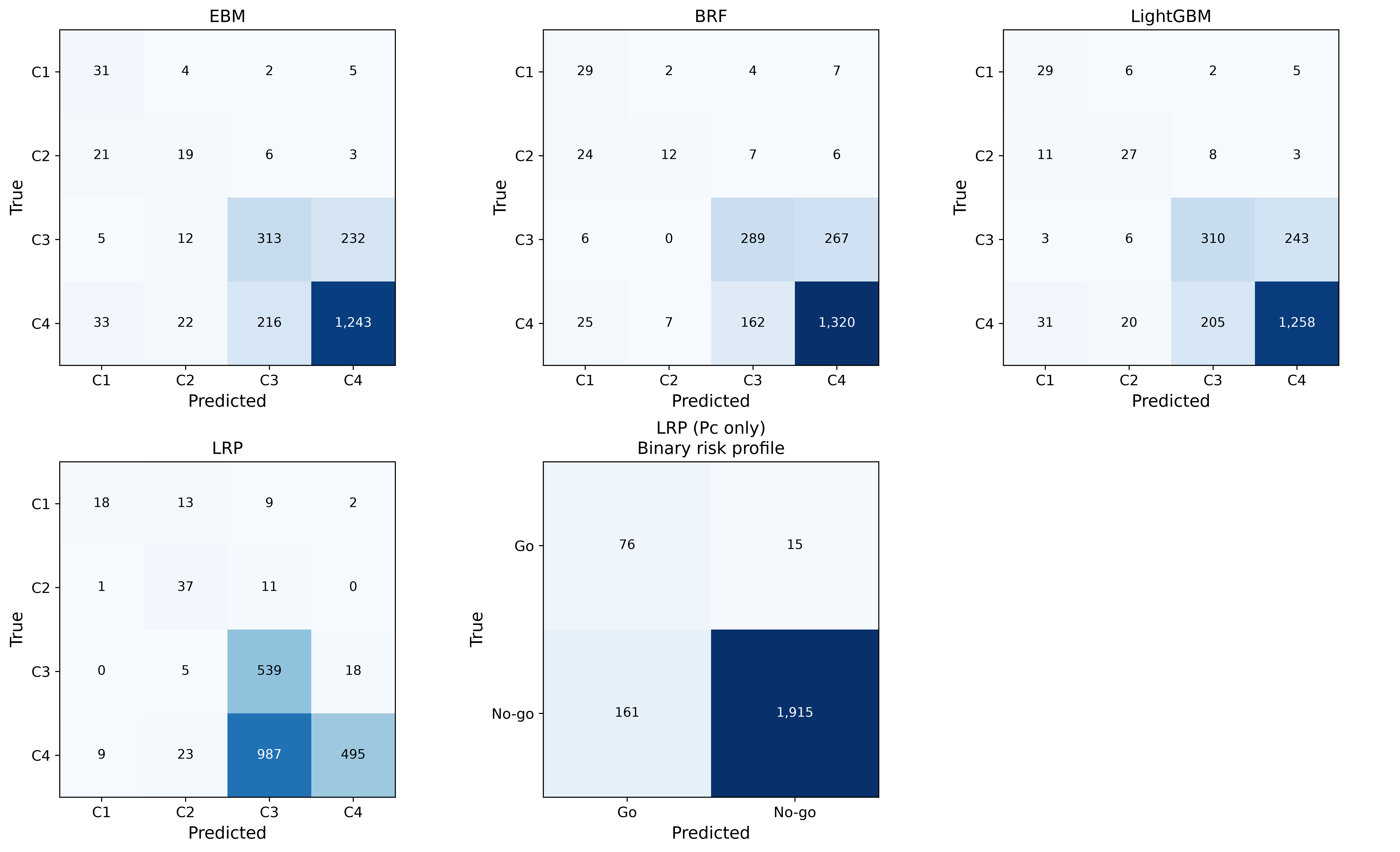}
    \caption{External-test confusion matrices for EBM,
    BRF, LightGBM, full LRP, and Pc-only LRP.
    The first four matrices evaluate C1--C4 decision
    states, while the Pc-only LRP matrix evaluates
    binary Go/No-go risk-profile classification.
    Rows indicate reference labels and columns
    indicate predicted labels.}
    \label{fig:external_confusion}
\end{figure*}

To further assess operational decision utility,
net benefit (NB) was evaluated on the external-test
population using Eq.~\ref{eq:net_benefit}.
With $p_t=3\times10^{-7}$, the resulting net
benefits were 0.0346 for EBM, 0.0309 for BRF,
and 0.0337 for LightGBM, compared with
0.0318 for LRP. EBM achieved the highest NB
among the evaluated classifiers, alongside its
leading OCS3 performance. The corresponding
classification outcomes are illustrated in
Fig.~\ref{fig:external_confusion}.

Of particular interest is EBM's performance relative
to the other classifiers. Compared with LRP, EBM
achieved a 14.2\% improvement in OCS3 and a
22.3\% reduction in ADMC. While LightGBM achieved
nearly identical composite performance and BRF
recorded a slightly lower ADMC, EBM offers an
additional advantage through its intrinsically
interpretable structure.

\begin{figure}[!t]
    \centering
    \includegraphics[
        width=0.60\linewidth,
        keepaspectratio
    ]{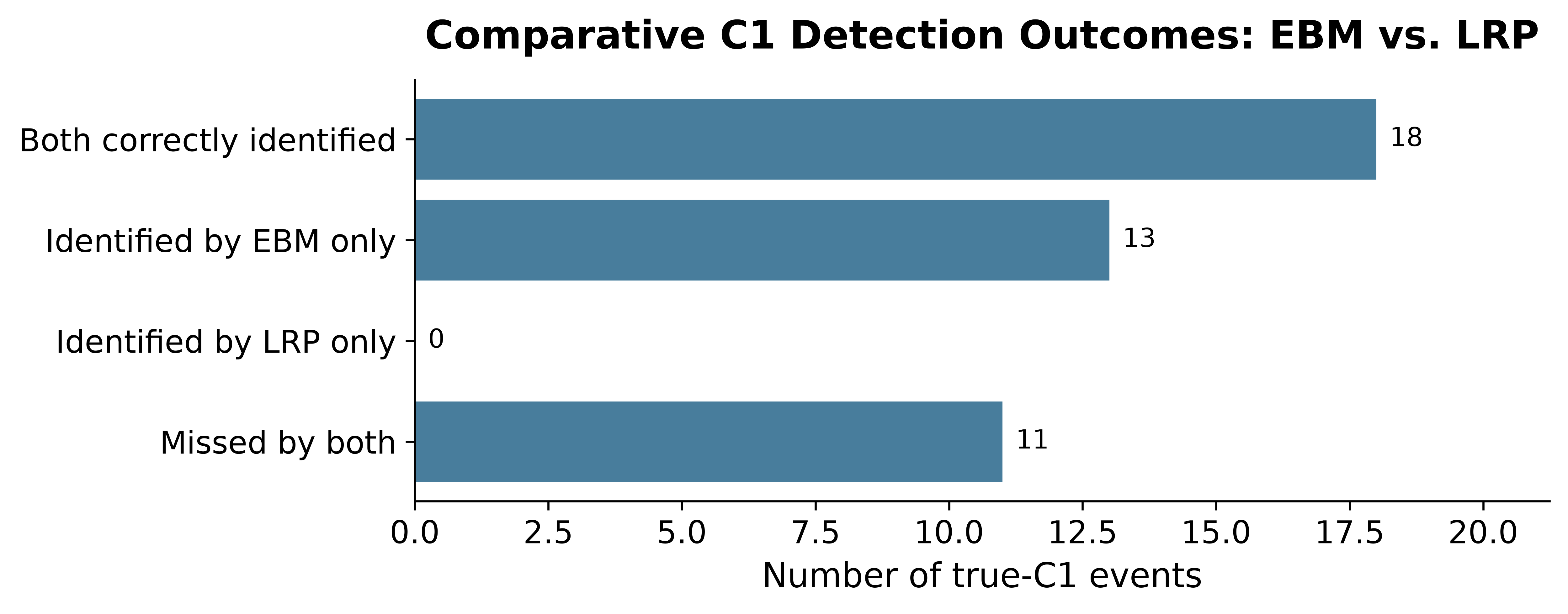}

    \caption{Comparison of C1 detection outcomes
    between EBM and the LRP baseline on the
    external-test dataset.}

    \label{fig:comparative_c1_outcomes}
\end{figure}

Figure~\ref{fig:comparative_c1_outcomes}
compares the C1 detection outcomes of EBM and
the LRP baseline on the external-test dataset.
Notably, EBM correctly identified all C1 events
detected by LRP, while additionally recovering
critical conjunctions missed by the baseline.

Unlike conventional ensemble methods that typically
require post-hoc explanation techniques, EBM allows
individual predictions to be traced directly to
the contributions of the underlying features.
This combination of competitive classification
performance and intrinsic interpretability
motivates its selection for the subsequent
explainability analysis.

\begin{table}[htbp]
    \centering
    \caption{External-test four-state classification
    performance against the full LRP baseline.}
    \label{tab:external_performance}
    \small
    \begin{tabular}{lcccccc}
        \toprule
        \textbf{Model} &
        \textbf{C1 Recall} &
        \textbf{Priority $F_2$} &
        \textbf{Macro-$F_1$} &
        \textbf{OCS3} &
        \textbf{ADMC} &
        \textbf{NB} \\
        \midrule
        EBM      & 0.738 & 0.734 & 0.557 & 0.691 & 0.425 & 0.0346\\
        LightGBM & 0.690 & 0.734 & 0.601 & 0.690 & 0.420 & 0.0337\\
        BRF      & 0.690 & 0.714 & 0.554 & 0.668 & 0.414 & 0.0309\\
        LRP      & 0.429 & 0.734 & 0.524 & 0.605 & 0.547 & 0.0318\\
        \bottomrule
    \end{tabular}
\end{table}


\section{EBM-Based MuDS-SCA for Explainable Conjunction Decision Support}
\label{sec:ebm_explainability_results}

\begin{figure*}[!t]
    \centering
    \includegraphics[
        width=\textwidth,
        keepaspectratio
    ]{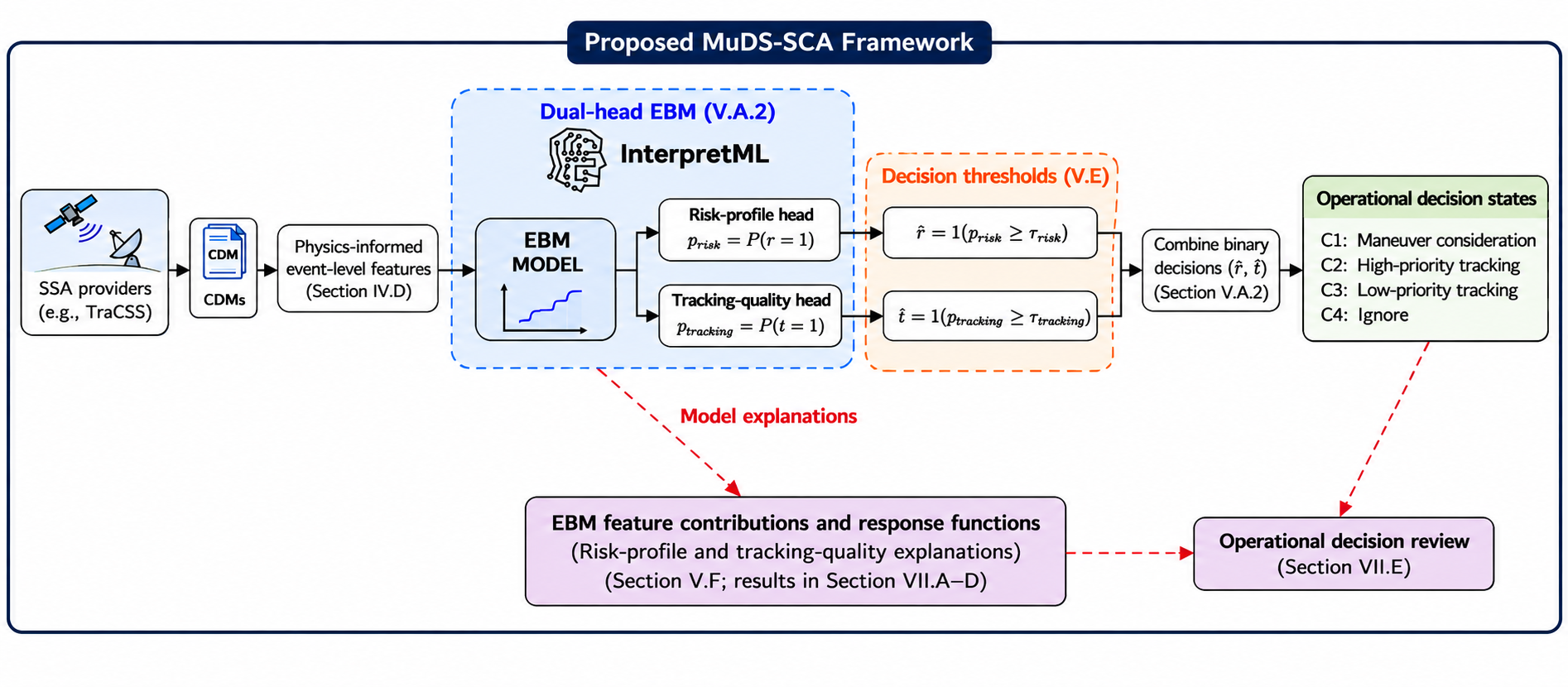}

    \caption{Proposed MuDS-SCA framework with Dual-head EBM architecture, showing
    risk-profile and tracking-quality prediction,
    decision-threshold application, classification
    into four operational decision states (C1--C4),
    and EBM explanations for operational decision
    review.}

    \label{fig:muds_sca_architecture}
\end{figure*}

Following the external-test comparison, the
dual-head EBM was selected for further explainability
analysis of the proposed MuDS-SCA framework due
to its competitive classification performance and
intrinsically interpretable structure.
Figure~\ref{fig:muds_sca_architecture} illustrates
the proposed MuDS-SCA framework with dual-head EBM architecture,
showing how risk-profile and tracking-quality
predictions are combined into four operational
decision states, with feature-level explanations
supporting decision review.

The following analysis examines the learned
feature relationships and individual conjunction
decisions, with particular attention to critical
event recovery, C1--C2 discrimination, and
classification failures.

\subsection{Global Interpretability of EBM}
\label{sec:ebm_global}

\begin{figure}[!t]
    \centering
    \includegraphics[
        width=\linewidth,
        keepaspectratio
    ]{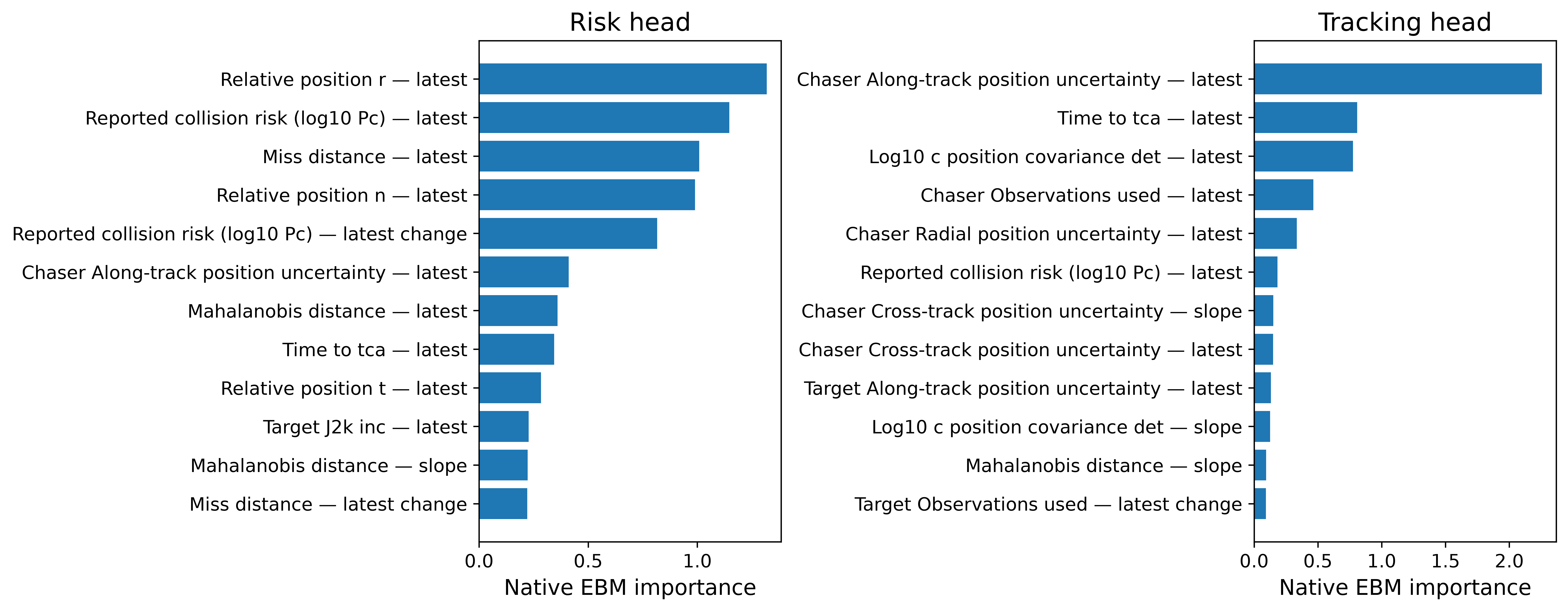}
    \caption{Global EBM feature importance for the
    risk-profile and tracking-quality heads.}
    \label{fig:ebm_global_importance}
\end{figure}

One advantage of EBM is that the influence of individual
features can be examined directly through its additive
model structure. Figure~\ref{fig:ebm_global_importance}
presents the global feature importance for the risk-profile
and tracking-quality heads.

For the risk-profile head, relative radial position, reported collision probability, and miss distance are among the most
influential predictors. In contrast, tracking-quality head
is primarily influenced by along-track positional
uncertainty, time to TCA, and other uncertainty
descriptors. These differences are consistent
with the separate objectives of the two prediction tasks,
where one evaluates conjunction criticality while the other
assesses the quality of the supporting orbital information.

\begin{figure}[!t]
    \centering
    \includegraphics[
        width=0.7\linewidth,
        keepaspectratio
    ]{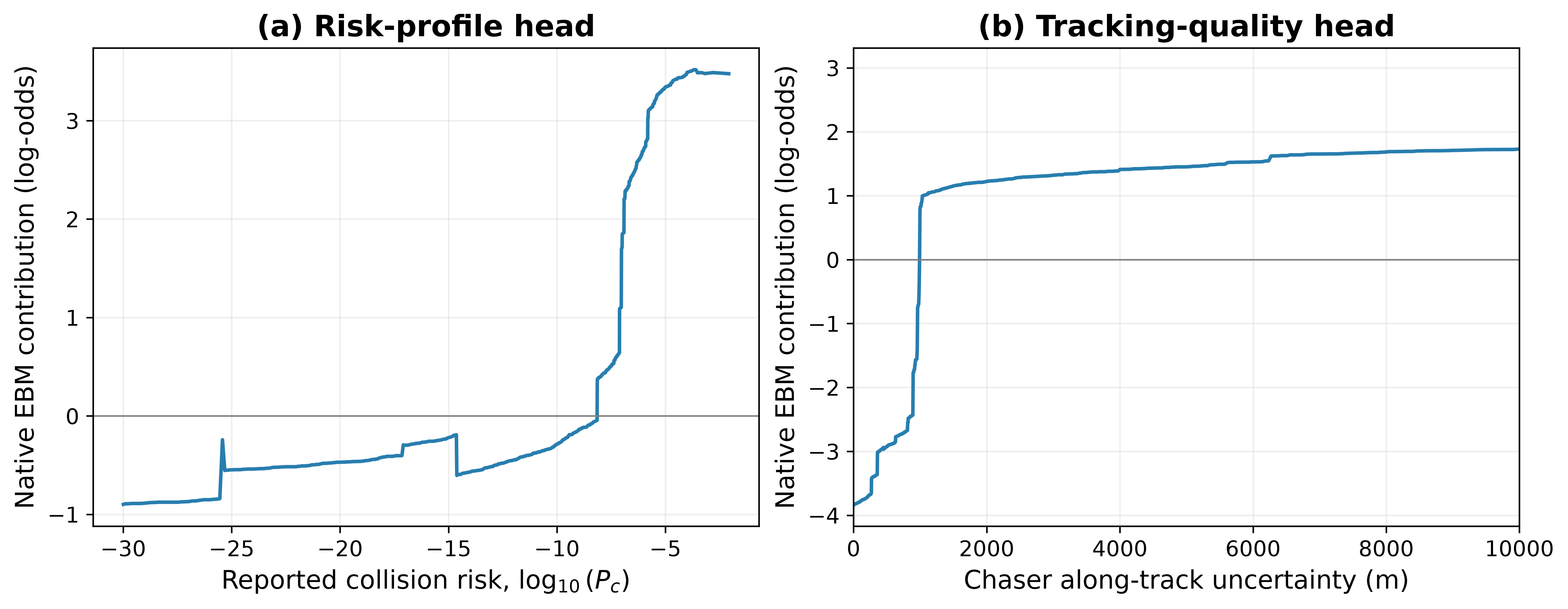}
    \caption{Native EBM response functions for
    (a) reported collision probability and
    (b) chaser along-track positional uncertainty.
    Contributions are expressed in log-odds.}
    \label{fig:ebm_native_responses}
\end{figure}

Beyond identifying important predictors, EBM also allows
their influence on the classification scores to be examined.
Figure~\ref{fig:ebm_native_responses} shows the native
response functions of reported collision risk and
chaser along-track positional uncertainty.

The risk-profile head contribution increases substantially with
reported collision probability, particularly at elevated
risk levels. For the tracking-quality head, along-track positional
uncertainty produces a pronounced nonlinear transition,
followed by a more gradual increase at higher uncertainty
levels. These response functions illustrate how EBM
captures nonlinear relationships while retaining the
ability to trace their contribution to individual predictions.

\subsection{C1--C2 Tracking-Quality Discrimination}
\label{sec:dual_head_explainability}

\begin{figure*}[!t]
    \centering
    \includegraphics[
        width=\textwidth,
        keepaspectratio
    ]{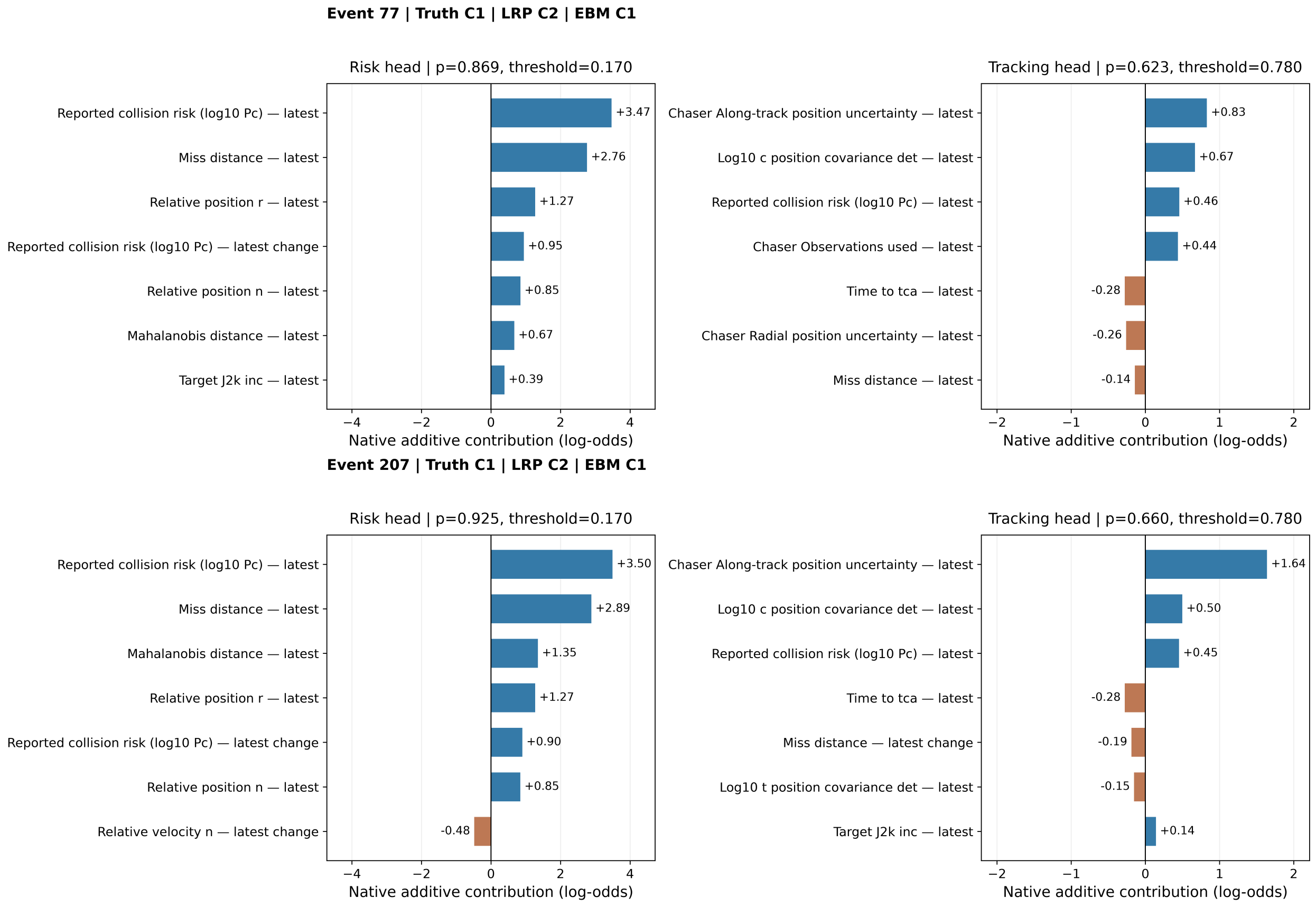}
    \caption{Native EBM risk-profile and tracking-quality contributions for
    Events~77 and 207, both correctly
    classified as C1 by EBM but assigned C2 by
    the LRP baseline.}
    \label{fig:ebm_tracking_discrimination}
\end{figure*}

Figure~\ref{fig:ebm_tracking_discrimination}
examines Events~77 and 207, both of which have
retrospective C1 reference labels but were assigned
C2 by the LRP baseline. EBM correctly classified
both events as C1.

For Event~77, the risk and tracking probabilities
were 0.869 and 0.623, respectively, while Event~207
produced corresponding probabilities of 0.925 and
0.660. In both cases, the risk probability exceeded
0.17, while the tracking probability remained below
0.78, resulting in C1 classifications.

The native explanations identify contributions from
chaser along-track uncertainty, covariance volume,
reported collision risk, and time to TCA.
For Event~207, along-track uncertainty contributed
+1.64 log-odds to the tracking-head score, while
the tracking probability remained 0.120 below
the selected threshold. These contributions allow
the factors influencing the C1--C2 distinction
to be examined directly.

\subsection{Critical Conjunction Recovery}
\label{sec:c1_recovery}

Two representative examples of EBM's ability to recover
critical conjunctions are Events~679 and 880, both of
which have retrospective reference labels of C1.
While the LRP baseline assigned both events to C3,
EBM correctly identified them as C1.

\begin{figure*}[!t]
    \centering
    \includegraphics[
        width=\textwidth,
        keepaspectratio
    ]{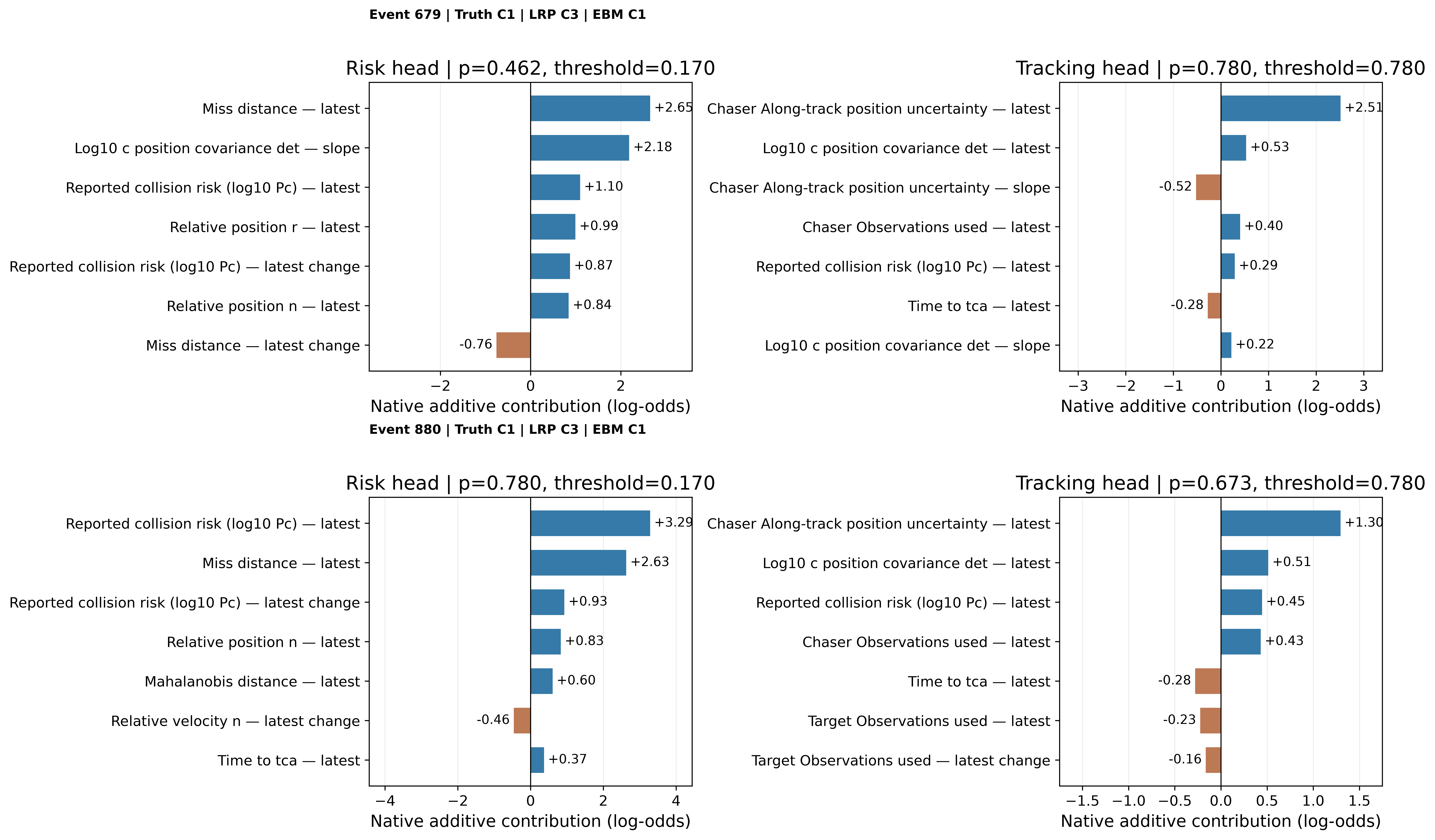}
    \caption{Native EBM risk-profile and tracking-quality
    contributions for Events~679 and 880, both
    correctly classified as C1 by EBM but assigned
    C3 by the LRP baseline.}
    \label{fig:ebm_critical_recovery}
\end{figure*}

As shown in Fig.~\ref{fig:ebm_critical_recovery},
Event~679 produced a risk-head probability of 0.462,
exceeding the selected threshold of 0.170, while
its tracking-head probability remained just below
the threshold of 0.780. For Event~880,
the corresponding probabilities were 0.780 and 0.673,
respectively, resulting in a C1 classification.

For Event~679, the leading positive risk-head
contributions were miss distance (+2.65 log-odds),
the temporal slope of chaser position covariance
volume (+2.18), and reported collision risk (+1.10).
The tracking head was primarily influenced by
chaser along-track uncertainty (+2.51), covariance
volume (+0.53), and observation-related information.

In contrast, Event~880 was primarily influenced
by reported collision risk (+3.29), miss distance
(+2.63), and the latest change in reported
collision risk (+0.93). Its tracking head was
influenced by along-track uncertainty (+1.30),
covariance volume (+0.51), reported collision
risk (+0.45), and observation-related information.

These examples illustrate an important advantage
of EBM over a classification result alone.
In addition to recovering two critical conjunctions
missed by the LRP baseline, the model provides
traceable explanations of how collision risk,
encounter geometry, and tracking information
contributed to the final C1 classifications.

\subsection{Critical Classification Failures and Limitations}
\label{sec:c1_failures}

Although EBM demonstrated strong critical-event
detection, some C1 conjunctions remained
misclassified. Among the 11 available true-C1
events missed by EBM, Events~117 and 253 were
selected for further examination. Both events
were classified as C4 by EBM and were also
missed by the LRP baseline, despite their
retrospective C1 reference labels.

\begin{figure}[!t]
    \centering
    \includegraphics[
        width=\linewidth,
        keepaspectratio
    ]{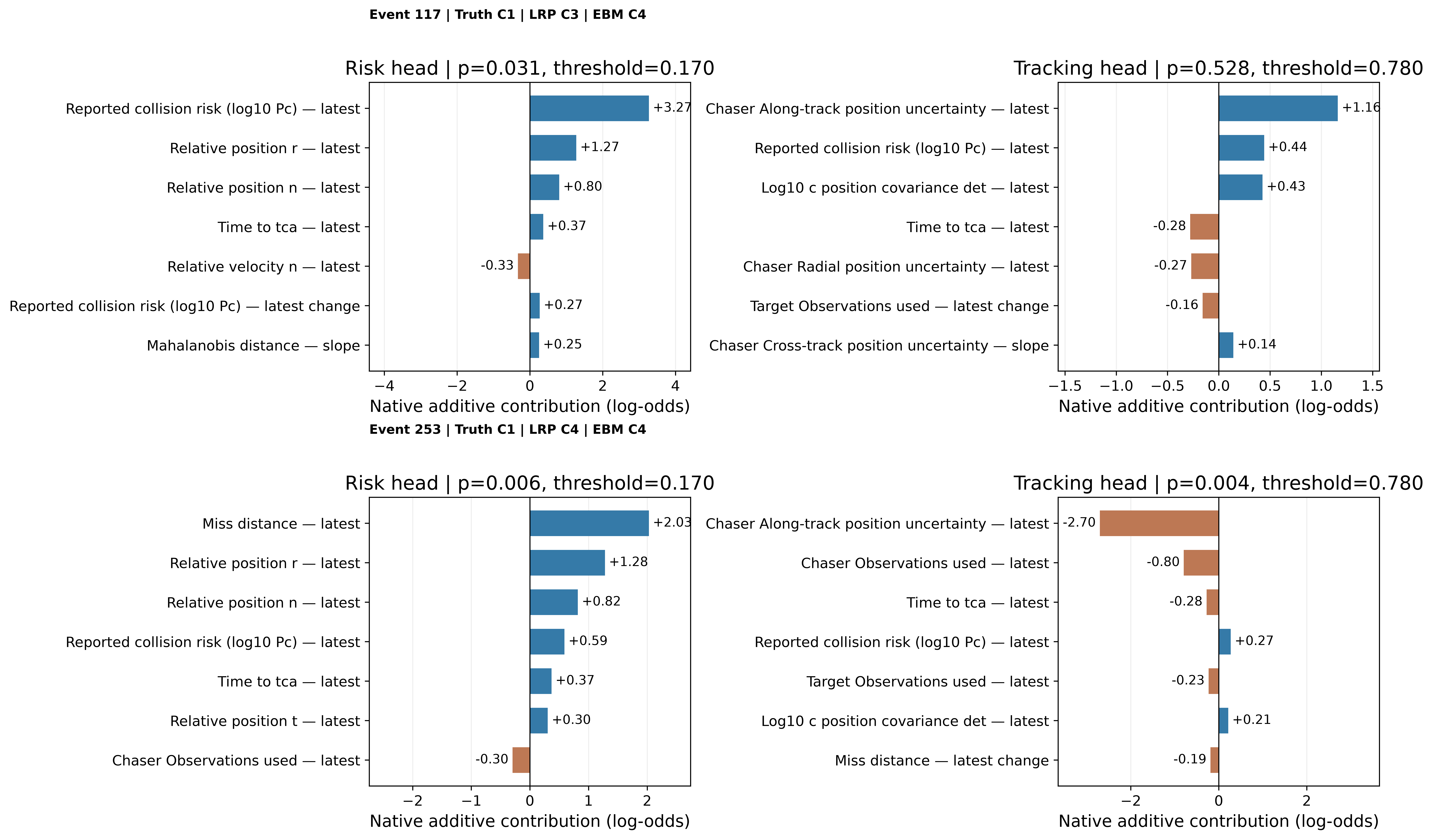}
    \caption{Native risk-profile and tracking-quality
    explanations for Events~117 and 253,
    representing true-C1 conjunctions
    misclassified by EBM as C4.}
    \label{fig:ebm_critical_failures}
\end{figure}

Figure~\ref{fig:ebm_critical_failures} presents
their native EBM explanations. The risk-head
probabilities were 0.031 and 0.006, respectively,
well below the selected threshold of 0.170.

Interestingly, both events exhibited positive
risk-related feature contributions. For Event~117,
reported collision risk (+3.27 log-odds) and
relative radial position (+1.27) were among the
leading positive contributions. For Event~253,
miss distance (+2.03) and relative radial position
(+1.28) were the most influential positive terms.
However, when combined with the remaining
feature contributions and model intercept,
these positive terms were insufficient to
raise the final risk-head probabilities above
the selected threshold.

These cases highlight the diagnostic value of
intrinsic interpretability in examining missed
critical conjunctions. Rather than treating
the incorrect classifications as isolated
prediction errors, the native explanations
allow the contributions of individual features
to be examined alongside the final risk-head
scores and decision thresholds. This provides
a basis for investigating the factors influencing
the missed risk assessments and identifying
potential areas for further model refinement.

While these explanations do not by themselves
establish probability miscalibration, the missed
events motivate further investigation of risk-head
calibration and its relationship with
operational threshold selection.

\subsection{Operational Decision Review}
\label{sec:operator_explainability}

The preceding case studies demonstrate how EBM
provides information for operational decision review
beyond the final C1--C4 classification. By exposing
the risk-profile and tracking-quality scores,
their respective thresholds, and individual feature
contributions, the framework allows the basis of
each conjunction assessment to be examined directly.

The recovered C1 events demonstrate how feature-level
explanations reveal the factors contributing to
critical conjunction identification, while the
C1--C2 cases highlight how tracking-quality
contributions influence the final classification.
In contrast, the misclassified C1 events illustrate
how individual risk-related features may contribute
positively to the risk score without exceeding the
selected decision threshold. 

Together, these findings highlight EBM's value beyond classification performance. By relating individual predictions to physically meaningful CDM features, EBM provides transparency into the factors underlying each operational decision state and its associated response. Beyond explaining individual classifications, these feature contributions could also support operator-specific conjunction review. For example, substantial positive contributions from selected risk-related features, such as collision probability, miss distance, or relative radial position, could be used to identify conjunctions warranting further examination according to an operator's risk priorities, even when the overall classification indicates C3/C4. This provides a potential basis for targeted conjunction review without modifying the underlying C1--C4 decision states.
\section{Conclusion}
\label{sec:conclusion}

This study proposed and investigated a multiclass
decision-support framework for satellite conjunction
avoidance (MuDS-SCA), combining collision risk,
encounter geometry, and tracking quality into four
operational decision states. To address the scarcity of critical conjunctions,
the framework incorporated TTLU-based temporal
sampling, covariance-based data augmentation,
power-based class weighting, and priority-event
replication.

The results demonstrate that the dual-head
architecture improved classification performance
relative to the single-head architecture across
the retained models, with LightGBM and EBM achieving particularly
competitive external-test results. 
On the external-test set, LightGBM achieved an
OCS3 of 0.690 and C1 Recall of 0.690, while EBM
achieved a leading OCS3 of 0.691 alongside a
higher C1 Recall of 0.738. Both models outperformed
the full LRP baseline, which recorded an OCS3
of 0.605 and C1 Recall of 0.429, with EBM achieving
a 14.2\% relative improvement in OCS3.

Of particular interest is EBM's ability to achieve
competitive classification performance while retaining
intrinsic interpretability. Unlike conventional
gradient-boosting ensembles, EBM allows individual
feature contributions to be examined directly without
requiring post-hoc explanation methods. The case studies
demonstrated how these explanations reveal the factors
underlying critical conjunctions recovered relative to
the LRP baseline, tracking-quality decisions, and
classification failures.

The significance of EBM's intrinsic interpretability
lies in its potential to help satellite operators
identify conjunctions that warrant further attention
based on their own risk priorities, even when the
model assigns a low-priority classification.
For example, operators could use substantial positive
contributions from selected risk-related features
to flag events for additional review without changing
their C1--C4 classifications. This could support
targeted conjunction review without requiring operators
to manually examine every event.

As conjunction alert volumes continue to increase, MuDS-SCA provides a basis for combining early conjunction screening and prioritization with explainable decision support. By considering both conjunction criticality and tracking quality, while retaining the ability to examine individual assessments, the framework supports the development of more interpretable approaches to operational conjunction decision-making.

The following research directions have been identified
for future work:

\begin{enumerate}
    \item \textbf{Independent dataset validation.}
    Evaluating the framework using independent conjunction
    datasets to assess generalization across different
    operational environments.

    \item \textbf{Probability calibration and threshold robustness.}
    Investigating the reliability of class-probability
    estimates and the sensitivity of classification
    performance to selected decision thresholds.

    \item \textbf{Tracking-quality sensitivity.}
    Assessing model performance under different
    tracking-quality conditions to examine the
    robustness of the dual-head framework.

    \item \textbf{Operator-facing decision support.}
    Exploring the integration of EBM explanations
    into operator-facing tools to support conjunction
    screening, prioritization, and decision review.
\end{enumerate}

\section*{Acknowledgments}
\label{sec:acknowledgments}
This research / project is supported by the Ministry of Education, Singapore, under the Academic Research Fund Tier 1 (FY2025).

Authors used ChatGPT developed by OpenAI for grammar checking, language polishing with the goal of improving the clarity of the manuscript. ChatGPT was also used to construct 2 figures of the research workflow and MuDS-SCA framework.The technical content, data analysis, results, and conclusions were developed and verified by the authors.


%
\bibliography{scitech_abstract}

\end{document}